\documentclass[aps,prd,twocolumn,superscriptaddress,10pt,nofootinbib, floatfix,raggedbottom,longbibliography]{revtex4-2}
\usepackage{tabularx}
\usepackage{graphicx}
\usepackage{amsmath}
\allowdisplaybreaks[1]
\usepackage{amssymb}
\usepackage{comment}
\usepackage{soul} 
\usepackage[dvipsnames]{xcolor}
\usepackage{xspace}
\usepackage{multirow}
\usepackage{natbib}
\usepackage{hyperref}
\hypersetup{hidelinks}
\usepackage{url}
\usepackage{booktabs}
\usepackage[normalem]{ulem}
\usepackage{orcidlink}
\usepackage[caption=false]{subfig}
\usepackage{cancel}

\usepackage{dcolumn}
\usepackage{bm}
\usepackage{upgreek}

\begin{document}

\title{Spin-spin effects on continuous gravitational waves from a triaxial neutron star \texorpdfstring{\\}{ }
in a compact binary}

\author{Fan-Yun He\orcidlink{0009-0005-9600-5846}}
\affiliation{National Gravitation Laboratory, MOE Key Laboratory of Fundamental Physical Quantities Measurements, Department of Astronomy and School of Physics, Huazhong University of Science and Technology, Wuhan 430074, China}

\author{Wen-Fan Feng\orcidlink{0000-0001-5033-6168}}
\email[Contact author: ]{fengwf@pku.edu.cn}
\affiliation{School of Physics and Optoelectronic Engineering, Yangtze University, Jingzhou 434023, China}

\author{Tan Liu\orcidlink{0000-0002-2898-1360}}
\email[Contact author: ]{lewton@mail.ustc.edu.cn}
\affiliation{School of Physics and Optoelectronic Engineering, Yangtze University, Jingzhou 434023, China}

\author{Yan Wang\orcidlink{0000-0001-8990-5700}}
\email[Contact author: ]{ywang12@hust.edu.cn}
\affiliation{National Gravitation Laboratory, MOE Key Laboratory of Fundamental Physical Quantities Measurements, Department of Astronomy and School of Physics, Huazhong University of Science and Technology, Wuhan 430074, China}

\date{\today}

\begin{abstract}
We investigate how spin-spin interactions modulate continuous gravitational
waves emitted by a precessing, triaxial neutron star in a compact
binary. We extend the previous spin–orbit-modulated waveform model to include 
spin–spin coupling and spin-down due to the star’s gravitational radiation.
By comparing waveform models with and without spin-spin coupling, 
we find that, for a stellar-mass black hole–neutron star binary with 
an orbital period of $2$ min, the spin-precession phase 
difference reaches $\sim1\,{\rm rad}$ in $10^7\,{\rm s}$, with a 
corresponding waveform mismatch of $0.28$.
Over the same interval, a double neutron star binary with a slowly spinning 
companion gives a mismatch of order $10^{-5}$. Therefore, 
spin-spin coupling appreciably modulates the continuous gravitational waves in
the black hole–neutron star system, while its effect remains small in the double neutron star system
with a slowly spinning companion.
\end{abstract}

\maketitle

\section{\label{sec:introduction}Introduction}

The first direct detection of gravitational waves (GWs), the binary 
black hole merger GW150914 observed by Advanced LIGO in 2015~\cite{abbottObservationGravitationalWaves2016}, 
marked the beginning of GW astronomy. 
The subsequent observation of GW170817, the inspiral of two neutron 
stars (NSs), opened a new window onto dense matter with 
GWs~\cite{abbottGW170817Observation2017,bailesGravitationalWavePhysics2021}.
During the late inspiral, the tidal response of each NS to its 
companion leaves an imprint on the orbital waveform that depends on 
the internal structure of the star~\cite{flanaganConstrainingTidalLove2008}.
In a compact Galactic double neutron star (DNS) binary, the orbital 
signal can lie in the band of LISA~\cite{colpiLISADefinitionStudy2024},
TianQin~\cite{2016CQGra..33c5010L}, or Taiji~\cite{huTaijiProgramSpace2017},
while continuous gravitational waves 
(CWs) from a rotating NS can fall in the band of Advanced LIGO~\cite{aasiAdvancedLIGO2015}, Advanced 
Virgo~\cite{acerneseAdvancedVirgo2015}, and KAGRA~\cite{akutsuKAGRADesign2021} 
or in that of the proposed Einstein Telescope~\cite{abacScienceEinsteinTelescope2025} 
and Cosmic Explorer~\cite{evansCosmicExplorerHorizon2021}.
Ground-based searches for CWs from known pulsars, supernova remnants,
and unknown NSs in isolated and binary systems have constrained CW amplitudes
without a confirmed detection~\cite{lvkKnownPulsarsO4a2025,lvkNarrowbandSearches2026,
lvkSupernovaRemnants2026,collaborationAllskySearchesContinuous2026,
collaborationAllskySearchContinuous2025a,covasWideParameterSpace2026}.
Detecting both the orbital signal and the NS's CW could constrain the spin geometry 
and the NS's moment of inertia~\cite{fengInferringBinaryParameters2024,
fengGalacticDoubleNeutron2025}, with pulsar timing providing a complementary 
probe of the moment of inertia~\cite{huMeasuringLenseThirring2024}.

A persistent nonaxisymmetric deformation can sustain CW emission from
a rotating NS~\cite{rilesSearchesContinuousWave2023,gittinsNeutronStarMountains2024}.
An unstable $r$-mode provides another possible emission
mechanism~\cite{anderssonUnstableModes1998}. Here we consider radiation
from the mass quadrupole of a precessing, triaxial NS. Rigid-body models
relate its CW spectrum and polarizations to the wobble angle and
triaxiality~\cite{zimmermannGravitationalWavesRotating1979,
zimmermannGravitationalWavesRotating1980,vandenbroeckGravitationalWaveSpectrum2005,
gaoTriaxiallyDeformedFreely2020}. For CW candidates identified in semicoherent searches, 
coherent follow-up with accurate waveform models can refine estimates of the source 
parameters~\cite{jaranowskiDataAnalysisGravitationalwave1998,wetteSearchesContinuous2023}.
In a binary, evidence for spin-orbit (SO) misalignment~\cite{poutanenStudyingGeometry2024}
motivates tracking how the direction of the emitting NS's spin angular
momentum changes over time.
Existing CW models include the resulting SO precession for circular
and eccentric orbits~\cite{fengEffectsSpinorbitCoupling2023,
fengEffectsOrbitalEccentricity2025}.

Studies of orbital GWs have developed analytic and semianalytic
descriptions of SO and spin-spin (SS) precession by exploiting the
separation between orbital, precession, and radiation reaction
timescales~\cite{apostolatosSpininducedOrbitalPrecession1994,
kesdenEffectivePotentialsMorphological2015,chatziioannouConstructingGravitationalWaves2017}.
Here SS includes both the mutual coupling of the two spins and the
coupling of each body's spin-induced quadrupole moment (SIQM) to the
companion's mass monopole. The latter allows the NS structure to
influence the spin dynamics~\cite{lahayeEfficientFullyPrecessing2023}.
These descriptions extend to eccentric binaries and long
inspirals~\cite{kleinEFPEEfficientFully2021,colinAnalyticalSolutionSpinning2026}.
However, none of the binary CW models described above account for SS interactions. Modeling the CW modulation 
requires combining the relativistic precession of the NS spin with the star’s rigid-body 
rotation to track the orientation of its radiating mass quadrupole.

In this work, we extend the rigid-body CW construction of
Ref.~\cite{fengEffectsSpinorbitCoupling2023} using the coupled
spin dynamics of Ref.~\cite{lahayeEfficientFullyPrecessing2023}.
We determine how SS interactions change the direction of
the NS spin and thereby modulate the amplitudes and phases
of $h_+$ and $h_\times$.
To combine this motion with the internal Euler rotation, we use the
condition of minimal rotation to fix the orientation of the two axes
perpendicular to this direction~\cite{boyleGeometricApproachPrecession2011}.
We include spin-down due to the NS’s CW emission through a quadratic
correction to its rotational phase~\cite{cutlerGravitationalWaveDamping2001,
jaranowskiDataAnalysisGravitationalwave1998}.
We average the conservative spin equations over a circular orbit
and hold the separation fixed to examine how SS
modulation accumulates over long observations.

To quantify the impact of SS coupling, we compare waveforms with 
and without this interaction for a black hole–neutron star (BHNS) 
binary with an orbital period of $120\,{\rm s}$ and a $23\,M_\odot$ black 
hole of dimensionless spin $0.4$.
Over an observation time of $10^7\,{\rm s}$, 
the maximum difference between the two models' predictions for the azimuthal
angle of the NS spin is $\sim 1\,{\rm rad}$, and the waveform mismatch
reaches $0.28$. For the DNS system 
with the same orbital period and a 
slowly spinning companion, the corresponding mismatch is of order
$10^{-5}$. Thus, SS coupling substantially modifies the 
CW waveform in the BHNS system with a rapidly spinning companion, 
while its effect remains small in the DNS system.

For the emitting NS considered here, spin-down reduces the rotational
frequency by a fraction of $\sim 10^{-9}$ over $10^7\,{\rm s}$.
Over the same interval, the rotational phase falls $4.9\,{\rm rad}$
behind that predicted for rotation at the initial frequency.

Section~\ref{sec:spin-evolution} introduces the binary spin dynamics
and derives how the direction of the NS spin evolves.
Section~\ref{sec:waveform} combines this motion with the internal
rotation of the NS to obtain the two CW polarizations.
Section~\ref{sec:comparison} compares the resulting waveforms for the
BHNS and DNS systems, and Sec.~\ref{sec:conclusion} discusses the
implications. Appendix~\ref{app:auxiliary} gives the coefficients
and cubic roots used to evolve the two spin projections in
Sec.~\ref{sec:spin-evolution}. In the single-spin model, the NS spin
precesses about that model's total angular momentum.
Appendix~\ref{app:SO1-common-frame} expresses this motion in the common
inertial frame used for the waveform
comparisons. We use geometrized units, $G=c=1$, and restore $G$ and
$c$ where needed.

\section{\label{sec:spin-evolution}Spin evolution of the binary system}

We label the NS whose CW signal we model as body 1, and its companion 
as body 2. Their spin angular momenta are denoted by
$\boldsymbol S_1$ and $\boldsymbol S_2$, respectively.
We use the conservative spin dynamics and projection method of
LaHaye et al.~\cite{lahayeEfficientFullyPrecessing2023}
to determine the motion of the emitting NS.
Their waveform construction follows the orbital direction,
whereas the CW considered here requires the direction of
$\boldsymbol S_1$ and the rotation of the NS principal axes.
We reconstruct the polar angle of \(\boldsymbol S_1\) from the 
spin projections and integrate its precession rate to obtain the 
azimuthal angle. These angles specify the spin direction used in 
Sec.~\ref{sec:waveform}.

\subsection{\label{subsec:spin-setup}Dynamical setup and reference models}
\label{subsec:SO-reference}

The masses of bodies 1 and 2 are $m_1$ and $m_2$, respectively.
We define the total mass $M=m_1+m_2$, mass fractions
$\mu_i=m_i/M$, mass difference parameter $\delta\mu=\mu_1-\mu_2$,
and symmetric mass ratio $\eta=\mu_1\mu_2$.
The orbital scale is characterized by the dimensionless
post-Newtonian parameter $y=\sqrt{M/r}$.
For a quasicircular orbit, $y\simeq\eta M^2/L$ at Newtonian order,
where $r$ is the orbital separation and $L$ is the magnitude
of the orbital angular momentum.
We retain $r$ and $L$ explicitly in the evolution equations to
match the quantities used in the waveform construction.

The orbital separation is held fixed, and radiation reaction
is neglected in the binary spin dynamics.
The magnitudes $L$ and $S_i=|\boldsymbol S_i|$ are therefore
constant, and the total angular momentum
$\boldsymbol J=\boldsymbol L+\boldsymbol S_1+\boldsymbol S_2$
is conserved.
We use the conservative spin equations averaged over an orbital
period in Ref.~\cite{lahayeEfficientFullyPrecessing2023}
and introduce the rescaled spins
$\boldsymbol s_i=\boldsymbol S_i/\mu_i$.
Here $L$, $S_i$, $J$, and $\boldsymbol s_i$ retain dimensions
of angular momentum.

The dimensionless spin magnitude of body $i$ is
$\chi_i=S_i/m_i^2$. Its SIQM is characterized by the coefficient
$\kappa_{Qi}$ through
\begin{equation}
\mathcal Q_i=-\kappa_{Qi}\chi_i^2m_i^3\,,
\label{eq:kappa-definition}
\end{equation}
where $\mathcal Q_i<0$ for an oblate,
axisymmetric compact object with positive $\kappa_{Qi}$.
The companion also induces a tidal quadrupole, whose nonresonant
magnitude is much smaller than the intrinsic stellar quadrupoles
retained here for the adopted parameters; we therefore neglect
this contribution~\cite{flanaganConstrainingTidalLove2008,
pnigourasDynamicalTidesSpinning2023}.
For a BH in general relativity,
$\kappa_Q=1$~\cite{krishnenduTestingBinaryBlack2017}.
Rotating NS models give $\kappa_Q>1$, with values that depend on
stellar structure~\cite{lahayeEfficientFullyPrecessing2023,
lyuProbingSpininducedQuadrupole2024}; the coefficients adopted
in the numerical examples are illustrative.

To distinguish the effects of SS interactions and spin-down in the
waveform comparisons below, we consider four models.
Table~\ref{tab:waveform-models} summarizes the binary spin dynamics
and the treatment of the internal NS rotation in each model.

\begin{table}[htb]
\caption{\label{tab:waveform-models}Binary spin dynamics and internal
rotation in the waveform models.}
\begin{tabularx}{\columnwidth}{@{}l>{\raggedright\arraybackslash}X@{}}
\toprule
Model & Description \\
\midrule
Full & Retains both spins and includes SO and SS interactions.
Spin-down contributes a quadratic correction to the internal
rotational phase. \\[2pt]
SO2 & Retains both spins with SO coupling alone and uses the same initial
angular momenta and spin-down prescription as Full. \\[2pt]
SO1 & Retains only $\boldsymbol S_1$ in the SO dynamics and uses
constant internal rotational and free-precession frequencies,
following the circular-orbit construction of
Ref.~\cite{fengEffectsSpinorbitCoupling2023}. \\[2pt]
SO2n & Uses the same binary spin evolution and initial data as SO2,
without spin-down. \\
\bottomrule
\end{tabularx}
\end{table}

For the Full model, the conservative spin equations averaged over an
orbital period are
\begin{widetext}
\begin{subequations}
\begin{align}
\frac{d\hat{\boldsymbol L}}{dt}
&=\frac{1}{2r^3}
\bigg[
\boldsymbol J+\frac{3}{\mu_1}
\left(1-\frac{\eta}{L}\hat{\boldsymbol L}\cdot(\kappa_{Q1}\boldsymbol s_1+\boldsymbol s_2)\right)\boldsymbol S_1
+\frac{3}{\mu_2}
\left(1-\frac{\eta}{L}\hat{\boldsymbol L}\cdot(\kappa_{Q2}\boldsymbol s_2+\boldsymbol s_1)\right)\boldsymbol S_2
\bigg]\times\hat{\boldsymbol L}\,,
\label{eq:Lhat-precession}
\\
\frac{d\boldsymbol s_1}{dt}
&=\frac{1}{2r^3}
\bigg[
\boldsymbol J+\frac{3}{\mu_1}
\left(1-\frac{\eta}{L}\hat{\boldsymbol L}\cdot(\kappa_{Q1}\boldsymbol s_1+\boldsymbol s_2)\right)\boldsymbol L
\bigg]\times\boldsymbol s_1\,,
\label{eq:s1-precession}
\\
\frac{d\boldsymbol s_2}{dt}
&=\frac{1}{2r^3}
\bigg[
\boldsymbol J+\frac{3}{\mu_2}
\left(1-\frac{\eta}{L}\hat{\boldsymbol L}\cdot(\kappa_{Q2}\boldsymbol s_2+\boldsymbol s_1)\right)\boldsymbol L
\bigg]\times\boldsymbol s_2\,.
\label{eq:s2-precession}
\end{align}
\end{subequations}
\end{widetext}

Full and SO2 start from the same angular momenta and conserve the
same $\boldsymbol J$. Comparing Full with the leading SO dynamics
of SO2~\cite{buonannoDetectingGravitationalWaves2003,choAnalyticKeplerianType2019}
therefore isolates the effect of SS interactions on the direction of
$\boldsymbol S_1$. In SO1, $\boldsymbol S_1$ precesses about
$\boldsymbol J_1=\boldsymbol L+\boldsymbol S_1$. We express this
motion in the same inertial frame before comparing the waveforms.

\begin{figure}[tbp]
\centering
\includegraphics[width=\columnwidth]{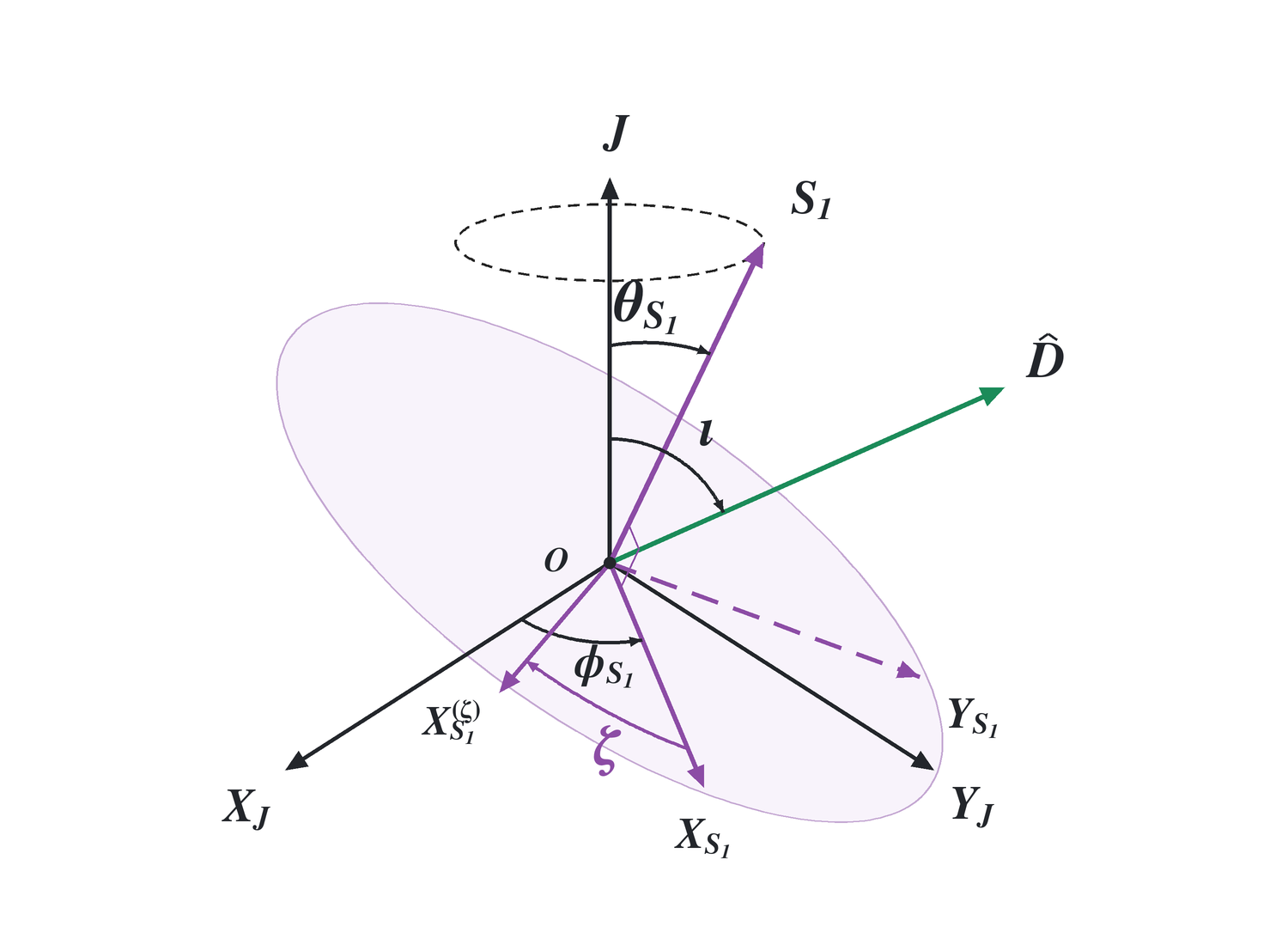}
\caption{\label{fig:pc3}Geometry of the spin and observer directions in the
common inertial frame. The black axes $X_J$ and $Y_J$ are perpendicular
to the conserved total angular momentum
$\boldsymbol J=\boldsymbol L+\boldsymbol S_1+\boldsymbol S_2$ of the Full
and SO2 models. Only $\boldsymbol S_1$ is shown separately. Its angle
with $\boldsymbol J$ is $\theta_{S_1}$, and the dashed circle illustrates
its precession about $\boldsymbol J$. The angle $\phi_{S_1}$ is measured
from $X_J$ to $X_{S_1}$ in the $X_J$--$Y_J$ plane. The purple axes
$X_{S_1}$ and $Y_{S_1}$ span the shaded plane perpendicular to
$\boldsymbol S_1$. In this plane, $\zeta$ is the angle from
$X_{S_1}$ to $X_{S_1}^{(\zeta)}$ about
$\boldsymbol S_1$. The green arrow $\hat{\boldsymbol D}$ points toward
the observer and makes an angle $\iota$ with $\boldsymbol J$ in the
$Y_J$--$\boldsymbol J$ plane.}
\end{figure}

We use the conserved $\boldsymbol J$ of Full and SO2 to define
the common inertial frame:
\begin{equation}
\hat{\boldsymbol e}_z=\hat{\boldsymbol J}\,,\qquad
\hat{\boldsymbol e}_x=
\frac{\hat{\boldsymbol S}_1(0)\times\hat{\boldsymbol J}}
{|\hat{\boldsymbol S}_1(0)\times\hat{\boldsymbol J}|}\,.
\label{eq:inertial-frame}
\end{equation}
The remaining axis completes an orthonormal triad with positive
orientation. For a nonaligned initial spin, this convention gives
$\phi_{S_1}(0)=0$. The direction of $\boldsymbol S_1$ is
$\hat{\boldsymbol S}_1
=(-\sin\theta_{S_1}\sin\phi_{S_1},
\sin\theta_{S_1}\cos\phi_{S_1},
\cos\theta_{S_1})$
in this basis.
Here $\theta_{S_1}$ is measured from $\boldsymbol J$, and
$\phi_{S_1}$ is measured from the positive $y$ axis toward
the negative $x$ axis.
The directions obtained from Full, SO1, and SO2 are all
expressed in this frame.
Figure~\ref{fig:pc3} illustrates the frame aligned with $\boldsymbol S_1$
and the inertial frame. With $\zeta$ denoting the rotation about
$\boldsymbol S_1$, the $z$--$x$--$z$ Euler angles
$(\phi_{S_1},-\theta_{S_1},\zeta)$ give the rotation from the spin
frame to the inertial frame aligned with $\boldsymbol J$.
The frame fixed in the body is introduced in Sec.~\ref{sec:waveform}.

The observer direction makes an angle $\iota$ with
$\hat{\boldsymbol e}_z=\hat{\boldsymbol J}$ and lies in the $y$--$z$ plane, with the observer
basis given by
\begin{equation}
\begin{aligned}
\hat{\boldsymbol D}
&=\sin\iota\,\hat{\boldsymbol e}_y
+\cos\iota\,\hat{\boldsymbol e}_z\,,\\
\hat{\boldsymbol v}
&=\cos\iota\,\hat{\boldsymbol e}_y
-\sin\iota\,\hat{\boldsymbol e}_z\,,\qquad
\hat{\boldsymbol w}=-\hat{\boldsymbol e}_x\,.
\end{aligned}
\label{eq:observer-basis}
\end{equation}

\subsection{\label{subsec:chi-delta-relation}Reconstruction of NS spin orientation}
\label{subsec:delta-chi-final}

For Full and SO2, we describe the spin geometry using the
dimensionless projections
\begin{equation}
\begin{aligned}
\chi_{\rm eff}=\frac{\hat{\boldsymbol L}\cdot(\boldsymbol s_1+\boldsymbol s_2)}{M^2}\,,\qquad  
\delta\chi=\frac{\hat{\boldsymbol L}\cdot(\boldsymbol s_1-\boldsymbol s_2)}{M^2}\, .
\end{aligned}
\label{eq:spin-projection-scalars}
\end{equation}
Let $\theta_L$ denote the angle between $\boldsymbol L$
and $\boldsymbol J$. Conservation of angular momentum gives
\begin{subequations}
\begin{align}
\cos\theta_L
&=\hat{\boldsymbol J}\cdot\hat{\boldsymbol L}
=\frac{1}{2J}\left[2L+M^2(\chi_{\mathrm{eff}}+\delta\mu\,\delta\chi)\right]\,,
\label{eq:cos-theta-L}
\\
\cos\theta_{S_1}
&=\frac{
J^2-L^2+S_1^2-S_2^2-Lm_2M(\chi_{\mathrm{eff}}-\delta\chi)
}{2S_1J}\,.
\label{eq:cos-theta-S1}
\end{align}
\end{subequations}

Equation~(\ref{eq:cos-theta-S1}) expresses the polar angle of
$\boldsymbol S_1$ in terms of $\chi_{\rm eff}$ and $\delta\chi$.
To follow this angle in time, we differentiate both projections using
the spin equations of the corresponding model, which gives
\begin{subequations}
\begin{align}
\frac{d\delta\chi}{dt}
&=
\frac{3}{M^2r^3}
A_{\delta\chi}
\left[\hat{\boldsymbol L}\cdot(\boldsymbol s_1\times\boldsymbol s_2)\right]\,,
\label{eq:delta-chi-dot}
\\
\frac{d\chi_{\mathrm{eff}}}{dt}
&=
\frac{3}{M^2r^3}
A_{\chi_{\mathrm{eff}}}
\left[\hat{\boldsymbol L}\cdot(\boldsymbol s_1\times\boldsymbol s_2)\right]\,.
\label{eq:chi-eff-dot}
\end{align}
\end{subequations}
The coefficients $A_{\delta\chi}$ and
$A_{\chi_{\rm eff}}$ are given in
Appendix~\ref{app:projection-averaging}.
For two Kerr BHs, $\kappa_{Q1}=\kappa_{Q2}=1$ gives
$A_{\chi_{\rm eff}}=0$, and $\chi_{\rm eff}$ is conserved at
this order~\cite{chatziioannouConstructingGravitationalWaves2017}.
An NS, however, typically has $\kappa_Q>1$. In the Full model,
$\chi_{\rm eff}$ therefore generally varies along with $\delta\chi$
as the spins precess.

To determine how $\chi_{\rm eff}$ changes with $\delta\chi$, we
divide Eq.~(\ref{eq:chi-eff-dot}) by Eq.~(\ref{eq:delta-chi-dot}).
The common scalar triple product cancels, giving
$d\chi_{\rm eff}/d\delta\chi=A_{\chi_{\rm eff}}/A_{\delta\chi}$.
To obtain the evolution of $\delta\chi$ in time, we square
Eq.~(\ref{eq:delta-chi-dot}) and express the squared triple product
in terms of the two projections and the conserved angular momenta.
This gives~\cite{kesdenEffectivePotentialsMorphological2015,chatziioannouConstructingGravitationalWaves2017,kleinEFPEEfficientFully2021}
\begin{align}
\left(\frac{d\delta\chi}{dt}\right)^2
&=
\frac{9LM^2}{4r^6\eta}
A_{\delta\chi}^2
\left(
\delta\mu\,\delta\chi^3+B\delta\chi^2+C\delta\chi+D
\right)\,.
\label{eq:delta-chi-eom}
\end{align}

The coefficients $B,C,D$ depend on $\chi_{\rm eff}$ and are given
with the triple-product identity in Appendix~\ref{app:spin-coefficients}.
To obtain an equation for $\delta\chi$ alone, we therefore need to
express $\chi_{\rm eff}$ in terms of $\delta\chi$. For the Full
model, we follow LaHaye et al.~\cite{lahayeEfficientFullyPrecessing2023}
in approximating the two projections as oscillations with a common
phase. Under the conditions given in Appendix~\ref{app:projection-averaging},
we estimate the cycle averages of $A_{\delta\chi}$ and
$A_{\chi_{\rm eff}}$ by evaluating them at the projection means
inferred from the initial derivatives (Appendix~\ref{app:initial-data-roots}).
Their ratio then gives the slope of the approximate linear relation
\begin{equation}
\begin{gathered}
\chi_{\mathrm{eff}}\simeq N_0+N_1\delta\chi\,,
\\
N_1=
\frac{A_{\chi_{\mathrm{eff}}}(\widetilde{\delta\chi},\widetilde{\chi}_{\rm eff})}
{A_{\delta\chi}(\widetilde{\delta\chi},\widetilde{\chi}_{\rm eff})}\,,
\, N_0=\widetilde{\chi}_{\rm eff}-N_1\widetilde{\delta\chi}\,,
\end{gathered}
\label{eq:chi-delta-linear}
\end{equation}
where the tildes denote the initial estimates of the projection means used
to fix $N_0$ and $N_1$. In the SO2 model, by contrast,
$A_{\delta\chi}$ and $A_{\chi_{\rm eff}}$ are already constant,
so the linear relation between $\chi_{\rm eff}$ and $\delta\chi$
is exact. Its coefficients are given in Appendix~\ref{app:projection-averaging}.

Substituting the linear relation for each model into
Eq.~(\ref{eq:delta-chi-eom}) gives a cubic polynomial in $\delta\chi$,
with coefficients listed in Appendix~\ref{app:spin-coefficients}.
In terms of its three roots, the evolution equation becomes
\begin{align}
\left(\frac{d\delta\chi}{dt}\right)^2
&=
-\frac{9LM^2}{4r^6\eta}
A_{\delta\chi}^2\frac{X_3}{\delta\mu}
(\delta\chi-\delta\chi_+)
(\delta\chi-\delta\chi_-)
\nonumber\\
&\quad\times
(\delta\chi_3-\delta\mu\,\delta\chi)\,.
\label{eq:delta-chi-reduced-factorized}
\end{align}
The projection $\delta\chi$ oscillates between the two roots
$\delta\chi_-$ and $\delta\chi_+$ that bracket its initial value.
Using the roots given in Appendix~\ref{app:initial-data-roots},
we write the solution in terms of the Jacobi elliptic function
$\operatorname{sn}(u,m)$, with $m$ denoting the elliptic
parameter~\cite{brizard2007primerellipticfunctionsapplications}:
\begin{subequations}
\begin{align}
\delta\chi(t)
&=
\delta\chi_-
+(\delta\chi_+-\delta\chi_-)\,
\operatorname{sn}^2[u_\chi(t),m_\chi]\,,
\label{eq:delta-chi-sn}
\\
m_\chi
&=
\frac{\delta\mu(\delta\chi_+-\delta\chi_-)}
{\delta\chi_3-\delta\mu\,\delta\chi_-}\,.
\label{eq:jacobi-m}
\end{align}
\end{subequations}
The parameter $m_\chi$ measures the width of the oscillation
interval relative to its separation from the third root.
When $m_\chi\ll1$, we approximate both projections by sinusoids
with the period of the reduced Jacobi solution. Since
$\operatorname{sn}^2(u,m_\chi)$ has period $2K(m_\chi)$,
the common angular frequency is
$|\Omega_\chi|=\pi|\dot u_\chi|/K(m_\chi)$, where $K$ is the
complete elliptic integral of the first kind.
With the common phase $\psi_\chi$ related to $u_\chi$
by Eq.~(\ref{eq:psi-period-map}), the two projections take the form
\begin{subequations}
\begin{align}
\delta\chi
&\simeq
\langle\delta\chi\rangle+G_{\delta\chi}\sin\psi_{\chi}\,,
\label{eq:delta-chi-sine}
\\
\chi_{\mathrm{eff}}
&\simeq
\langle\chi_{\mathrm{eff}}\rangle+G_{\chi_{\mathrm{eff}}}\sin\psi_{\chi}\,.
\label{eq:chi-eff-sine}
\end{align}
\end{subequations}

The two endpoints fix the mean and signed amplitude of $\delta\chi$.
The linear relation between the projections then gives the
corresponding quantities for $\chi_{\rm eff}$:
\begin{subequations}
\begin{align}
\langle\delta\chi\rangle
&=\frac{1}{2}(\delta\chi_++\delta\chi_-)\,,
&
G_{\delta\chi}
&=\frac{1}{2}(\delta\chi_+-\delta\chi_-)\,,
\label{eq:delta-chi-mean-amp}
\\
\langle\chi_{\mathrm{eff}}\rangle
&=N_0+N_1\langle\delta\chi\rangle\,,
&
G_{\chi_{\mathrm{eff}}}
&=N_1G_{\delta\chi}\,.
\label{eq:chi-eff-mean-amp}
\end{align}
\end{subequations}
This approximation preserves the oscillation range and the reduced
Jacobi period, with periodic corrections of order $m_\chi$ to the
sinusoidal shape. For the Full model, the period also depends on
the approximations used to relate the projections and average
their coefficients. With the root labels of Appendix~\ref{app:initial-data-roots},
$G_{\delta\chi}$ has the sign of $\delta\mu$.
The initial projection $\delta\chi_0$ then fixes the phase on the
branch $\psi_{\chi,0}\in[-\pi/2,\pi/2]$ through
\begin{equation}
\psi_{\chi,0}
=
\arcsin\left[
\frac{\delta\chi_0-\langle\delta\chi\rangle}
{G_{\delta\chi}}
\right]\,.
\label{eq:psi-initial}
\end{equation}
With the orbital separation fixed, the reduced Jacobi period gives a
constant frequency. For the Full model, we evaluate $A_{\delta\chi}$
at the means in Eqs.~(\ref{eq:delta-chi-mean-amp}) and
(\ref{eq:chi-eff-mean-amp}), as described in
Appendix~\ref{app:projection-averaging}. The frequency magnitude is
\begin{equation}
|\Omega_{\chi}|
=
\frac{\pi}{2K(m_\chi)}
\frac{3}{2r^3}|A_{\delta\chi}|
\sqrt{\left|
\frac{LM^2X_3}{\delta\mu\,\eta}
(\delta\chi_3-\delta\mu\,\delta\chi_-)
\right|}\,.
\label{eq:psi-frequency}
\end{equation}

The period fixes $|\Omega_\chi|$, while the initial direction of
motion fixes its sign. For the parameters considered here,
$A_{\delta\chi}>0$, so Eq.~(\ref{eq:delta-chi-dot}) gives the sign
of the initial projection derivative from the scalar triple product.
Since $G_{\delta\chi}$ has the sign of $\delta\mu$, we obtain
\begin{equation}
\begin{aligned}
\operatorname{sgn}(\Omega_{\chi})
&=
\operatorname{sgn}\!\left[
\hat{\boldsymbol L}\cdot
(\boldsymbol s_1\times\boldsymbol s_2)
\right]_{t=0}
\operatorname{sgn}(\delta\mu)\,.
\end{aligned}
\label{eq:spin-projection-signs}
\end{equation}
Appendix~\ref{app:initial-data-roots} expresses the sign of the
 triple product in terms of the initial spin angles. The common
  phase of the two projections then evolves as
\begin{equation}
\psi_{\chi}(t)
=
\Omega_{\chi}t+\psi_{\chi,0}\,.
\label{eq:psi-reduced}
\end{equation}
With the time dependence of both projections specified,
Eq.~(\ref{eq:cos-theta-S1}) gives the polar motion of $\boldsymbol S_1$:
\begin{equation}
\cos\theta_{S_1}(t)
\simeq\bar{c}_{S_1}+G_{c_{S_1}}\sin\psi_{\chi}\,,
\label{eq:theta-S1-sine}
\end{equation}
where the mean and signed amplitude are given in
Appendix~\ref{app:precession-coefficients}. To obtain the azimuthal
motion in the Full model, we project Eq.~(\ref{eq:s1-precession})
along $\hat{\boldsymbol J}\times\boldsymbol S_1$, which gives the
precession rate
\begin{align}
\Omega_{\mathrm{pre}}
\equiv
\frac{d\phi_{S_1}}{dt}
&=
\frac{1}{S_1^2\sin^2\theta_{S_1}}
\frac{d\boldsymbol S_1}{dt}\cdot(\hat{\boldsymbol J}\times\boldsymbol S_1)
\nonumber\\
&=
\frac{J}{2r^3}
\biggl[
1-\frac{3L\bigl(A_{\delta\chi}-A_{\chi_{\mathrm{eff}}}\bigr)}{J\mu_1\sin^2\theta_{S_1}}
\nonumber\\
&\quad\times
\left[
\frac{\mu_1M^2\cos\theta_{S_1}}{2S_1}
(\chi_{\mathrm{eff}}+\delta\chi)
-\cos\theta_L
\right]
\biggr]\,.
\label{eq:Omega-pre}
\end{align}

Differentiating Eq.~(\ref{eq:theta-S1-sine}) gives the nutation rate
\begin{equation}
\Omega_{\mathrm{nut}}
\equiv-\dot\theta_{S_1}
\simeq
\frac{G_{c_{S_1}}\Omega_{\chi}\cos\psi_{\chi}}
{\sin\theta_{S_1}(t)}\,.
\label{eq:Omega-nut}
\end{equation}
Substituting the two sinusoidal projections into Eq.~(\ref{eq:Omega-pre})
 expresses the precession rate as a function of $\psi_\chi$,
\begin{align}
\Omega_{\rm pre}
&\simeq\Phi_1^S+\Phi_2^S\sin\psi_\chi
\nonumber\\
&\quad+\Phi_3^S\frac{\sqrt{1-H_4^2}}{1+H_4\sin\psi_\chi}
+\Phi_4^S\frac{\sqrt{1-H_5^2}}{1+H_5\sin\psi_\chi}\,,
\label{eq:Omega-pre-decomp}
\end{align}
where the coefficients are given in Appendix~\ref{app:precession-coefficients}. 
Since $\dot\psi_\chi=\Omega_\chi$ is constant, integrating 
Eq.~(\ref{eq:Omega-pre-decomp}) gives the azimuthal angle of 
$\boldsymbol S_1$,
\begin{align}
\phi_{S_1}(t)
&\simeq\Phi_0^S+\Phi_1^S t
-\frac{\Phi_2^S}{\Omega_\chi}\cos\psi_\chi(t)
\nonumber\\
&\quad+\frac{2\Phi_3^S}{\Omega_\chi}
\arctan\!\left[
\frac{H_4+\tan\!\bigl(\psi_\chi(t)/2\bigr)}{\sqrt{1-H_4^2}}
\right]
\nonumber\\
&\quad+\frac{2\Phi_4^S}{\Omega_\chi}
\arctan\!\left[
\frac{H_5+\tan\!\bigl(\psi_\chi(t)/2\bigr)}{\sqrt{1-H_5^2}}
\right]\,.
\label{eq:phi-S1}
\end{align}

Throughout this paper, inverse-tangent branches are chosen so that
the angles vary continuously with time from their prescribed initial
values. The constant $\Phi_0^S$ is fixed by $\phi_{S_1}(0)=0$.
The same procedure gives the SO2 azimuthal angle with the coefficients
in Appendix~\ref{app:precession-coefficients}. For SO1,
Appendix~\ref{app:SO1-common-frame} gives the spin direction directly
by expressing uniform precession about $\boldsymbol J_1$ in the
common inertial frame.

\section{\label{sec:waveform}Time-domain waveform construction}

A triaxial NS emits CWs as its permanent mass quadrupole rotates
in the inertial frame. We use an isolated NS with the same initial
internal motion and inertia as the reference and treat the angular
velocity associated with the external precession and nutation as a
small perturbation. We obtain $h_+$ and $h_\times$ by combining the
internal rotation with the precession of $\boldsymbol S_1$ derived
in Sec.~\ref{sec:spin-evolution}, which modulates both polarizations.

\subsection{NS rotation and accumulated phases}
\label{subsec:waveform-scope}
\label{subsec:waveform-frames}
\label{subsec:isolated-rigid-body}

The principal moments satisfy $I_1<I_2<I_3$. For the internal
reference motion, the initial angular velocity in the principal-axis
frame is $(a,0,b)$. We define the poloidal ellipticity $\epsilon$,
the triaxiality parameter $\kappa_c$, and the wobble parameter
$\gamma$ by
\begin{equation}
\epsilon=\frac{I_3-I_1}{I_3}\,,\qquad
\kappa_c=\frac{1}{16}\frac{I_3}{I_1}
\frac{I_2-I_1}{I_3-I_2}\,,\qquad
\gamma=\frac{aI_1}{bI_3}\,.
\label{eq:rigid-body-parameters}
\end{equation}
The corresponding spin magnitude is
$S_1=I_3b\sqrt{1+\gamma^2}$, which we use in the binary spin dynamics.

Our NS model distinguishes a permanent deformation fixed in the star
from an axisymmetric deformation induced by rotation and aligned with
the spin~\cite{cutlerGravitationalWaveDamping2001}. The permanent
triaxial deformation determines the free precession and produces the
three CW components as the star rotates. The spin-induced quadrupole
$\mathcal Q_1$ in Eq.~(\ref{eq:kappa-definition}) couples to the
companion's gravitational field, changing the direction of
$\boldsymbol S_1$ and thus modulating the CWs.

For an isolated triaxial NS, the angular velocity along the principal
axes is given by the Jacobi solution~\cite{zimmermannGravitationalWavesRotating1979,zimmermannGravitationalWavesRotating1980,vandenbroeckGravitationalWaveSpectrum2005,fengEffectsSpinorbitCoupling2023},

\begin{equation}
\begin{aligned}
\Omega_{1,\rm rb}^{J}&=a\,\mathrm{cn}\left(u,m_{\rm rb}\right)\,,
\\
\Omega_{2,\rm rb}^{J}
&=a\frac{1+16\kappa_c(1-\epsilon)}{\sqrt{1+16\kappa_c}}\,
\mathrm{sn}\left(u,m_{\rm rb}\right)\,,
\\
\Omega_{3,\rm rb}^{J}&=b\,\mathrm{dn}\left(u,m_{\rm rb}\right)\,,
\end{aligned}
\label{eq:Omega-Jacobi-rigid-body}
\end{equation}
where the elliptic parameter and argument are
\begin{equation}
m_{\rm rb}=16\kappa_c\gamma^2\,,\qquad
u=\frac{b\epsilon t}{(1-\epsilon)\sqrt{1+16\kappa_c}}\,.
\label{eq:Jacobi-argument-modulus}
\end{equation}

\begin{samepage}
Following Ref.~\cite{fengEffectsSpinorbitCoupling2023}, we define
the angular frequencies of internal free precession and rotation,
$\Omega_{\rm p}$ and $\Omega_{\rm r}$, by
\begin{equation}
\Omega_{\rm p}
=\frac{\pi b\epsilon}
{2K(m_{\rm rb})(1-\epsilon)\sqrt{1+16\kappa_c}}\,,
\label{eq:Jacobi-period-frequency}
\end{equation}
\end{samepage}

\begin{equation}
\begin{aligned}
\Omega_{\rm r}={}&b\sqrt{1+\gamma^2}
\left[1+\left(\frac{I_3}{I_1}-1\right)
\frac{\Pi(-16\kappa_c\mid m_{\rm rb})}{K(m_{\rm rb})}\right]\\
&-\Omega_{\rm p}\, ,
\end{aligned}
\label{eq:spin-down-reference-frequency}
\end{equation}
where $K(m)$ and $\Pi(n\mid m)$ are the complete elliptic integrals
of the first and third kinds. The phases $\Phi_{\rm p}$ and $\Phi_{\rm r}$ have leading terms $\Omega_{{\rm p},0}t$ and $\Omega_{{\rm r},0}t$,
respectively, with $\Omega_{{\rm r},0}=2\pi/P_{{\rm spin},1}$.
We write the internal rotation as
$R_{\rm free}=R_z(\phi)R_x(\theta)R_z(\psi)$, with $\phi(0)=0$ and
$\psi(0)=\pi/2$. For small wobble and triaxiality, we expand the
Euler angles of the precessing NS in $\gamma$ and $\kappa_c$.
Keeping terms through $O(\gamma^2)$ and $O(\kappa_c^2)$,
including the mixed term $O(\gamma\kappa_c)$, we obtain
the following expressions

\begin{subequations}
\begin{align}
\cos\theta&\simeq1-\frac{\gamma^2}{2}\,,\quad
\sin\theta\simeq\gamma+8\gamma\kappa_c\sin^2(\Phi_{\rm p}(t))\,,
\label{eq:euler-theta}
\\
\cos\phi&\simeq\cos(\Phi_{\rm r}(t)+\Phi_{\rm p}(t))\,,\quad
\sin\phi\simeq\sin(\Phi_{\rm r}(t)+\Phi_{\rm p}(t))\,,
\label{eq:euler-phi}
\\
\cos\psi
&\simeq
\sin(\Phi_{\rm p}(t))
+8\kappa_c\sin(\Phi_{\rm p}(t))\cos^2(\Phi_{\rm p}(t))
\nonumber\\
&\quad
+8\kappa_c^2
\left[3\sin(3\Phi_{\rm p}(t))-13\sin(\Phi_{\rm p}(t))\right]
\cos^2(\Phi_{\rm p}(t))\,,
\label{eq:euler-cospsi}
\\
\sin\psi
&\simeq
\cos(\Phi_{\rm p}(t))
-8\kappa_c\sin^2(\Phi_{\rm p}(t))\cos(\Phi_{\rm p}(t))
\nonumber\\
&\quad
+96\kappa_c^2\sin^4(\Phi_{\rm p}(t))\cos(\Phi_{\rm p}(t))\,.
\label{eq:euler-sinpsi}
\end{align}
\end{subequations}

When the permanent deformation wobbles, its time-dependent mass
quadrupole radiates energy and angular momentum, even for an isolated
NS~\cite{cutlerGravitationalWaveDamping2001}. Equatorial asymmetry
also gives rise to CW emission during rotation about a principal axis
\cite{zimmermannGravitationalWavesRotating1979,zimmermannGravitationalWavesRotating1980}.
Both contributions enter the secular spin-down rate. The equatorial
ellipticity is

\begin{equation}
\varepsilon=\frac{I_2-I_1}{I_3}
=\frac{16\epsilon\kappa_c(1-\epsilon)}
 {1+16\kappa_c(1-\epsilon)}\,.
\label{eq:spin-down-triaxiality-ratio}
\end{equation}

Let $\overline P$ and $\overline{\mathcal F}_S$ be the positive
energy and spin-angular-momentum fluxes, averaged over the
torque-free motion at fixed slow initial data.
Following the energy and angular momentum balance approach
of Ref.~\cite{cutlerGravitationalWaveDamping2001},
we write $\dot E=-\overline P$ and
$\dot S=-\overline{\mathcal F}_S$.
Here $E$ is the internal rotational energy.
To leading order in $\epsilon$,
$\Omega_{\rm r}=S/I_3+O(\epsilon\Omega_{\rm r})$ and
$\overline P\simeq\Omega_{\rm r}\overline{\mathcal F}_S$ at this order,
so that
\begin{equation}
\dot\Omega_{\rm r}\simeq-\frac{\overline{\mathcal F}_S}{I_3}
 \simeq-\frac{\overline P}{I_3\Omega_{\rm r}}\,.
\label{eq:spin-down-balance}
\end{equation}
Following the quadrupole luminosity calculation of
Ref.~\cite{zimmermannGravitationalWavesRotating1980},
we average the radiated power over the Jacobi motion,
holding the slowly evolving quantities fixed during
each internal cycle. Expressing the result in terms of
$\epsilon$, $\gamma$, and $\kappa_c$, we retain the
leading $\epsilon^2$ contribution and the terms
proportional to $\gamma^2$, $\gamma^4$,
$\kappa_c\gamma^2$, and $\kappa_c^2$.
In geometrized units, this gives

\begin{equation}
\overline P \simeq \frac{2}{5}I_3^2\epsilon^2\Omega_{\rm r}^6
\times\left(\gamma^2+14\gamma^4-8\kappa_c\gamma^2
+4096\kappa_c^2\right)\,.
\label{eq:spin-down-averaged-power}
\end{equation}
Evaluating the balance at $t=0$ and restoring $G$ and $c$ gives
\begin{equation}
\dot\Omega_{{\rm r},0}\simeq-\frac{2GI_3\epsilon^2\Omega_{{\rm r},0}^5}{5c^5}
\left[\gamma^2+14\gamma^4-8\kappa_c\gamma^2
+4096\kappa_c^2\right]\,.
\label{eq:CW-spin-down}
\end{equation}

The leading losses from wobble and equatorial deformation in
Eq.~(\ref{eq:CW-spin-down}) are proportional to $\gamma^2$ and
$4096\kappa_c^2$, respectively. Because a correction to
$\dot\Omega_{{\rm r},0}$ accumulates in the rotational phase, we
also retain the finite-wobble term $14\gamma^4$ and the leading
triaxial correction to the wobble term, $-8\kappa_c\gamma^2$.
For principal-axis rotation, the result reduces to
$\dot\Omega_{\rm r}=-(32I_3\varepsilon^2/5)\Omega_{\rm r}^5$ in
geometrized units. The biaxial limit gives the wobble result through
$O(\gamma^4)$~\cite{cutlerGravitationalWaveDamping2001}.

For the NS parameters in Sec.~\ref{sec:comparison}, energy and
angular momentum balance with the fluxes averaged over the Jacobi
motion give fractional decreases of a few parts in $10^{11}$ in $b$
and a few parts in $10^7$ in $\gamma$ over $T=10^7\,{\rm s}$.
We hold both fixed in the leading amplitudes. At $t=0$, we find
$\dot\Omega_{{\rm r},0}\sim-10^{-13}\,{\rm rad\,s^{-2}}$,
$\dot\Omega_{{\rm p},0}\sim-10^{-20}\,{\rm rad\,s^{-2}}$, and
$\ddot\Omega_{{\rm r},0}\sim10^{-26}\,{\rm rad\,s^{-3}}$.
Over the same interval, $\dot\Omega_{{\rm r},0}T^2/2$ accumulates
several radians, whereas $\dot\Omega_{{\rm p},0}T^2/2$ and
$\ddot\Omega_{{\rm r},0}T^3/6$ are each of order
$10^{-6}\,{\rm rad}$. We therefore use
$\Phi_{\rm p}(t)\simeq\Omega_{{\rm p},0}t$ for internal free precession.
The rotational phase follows from
$\Phi_{\rm r}(t)=\int_0^t\Omega_{\rm r}(s)\,ds$. Expanding the
rotational frequency about its initial value,
$\Omega_{\rm r}(t)\simeq\Omega_{{\rm r},0}+\dot\Omega_{{\rm r},0}t$,
and integrating gives

\begin{equation}
\Phi_{\rm r}(t)\simeq\Omega_{{\rm r},0}t
+\frac12\dot\Omega_{{\rm r},0}t^2\,.
\label{eq:spin-down-r-phase}
\end{equation}
We now combine the internal rotation with the motion of
$\boldsymbol S_1$. Using the angles obtained in
Sec.~\ref{sec:spin-evolution}, we define reference axes
whose third axis is aligned with $\boldsymbol S_1$ through
\begin{equation}
\mathcal T=R_z(\phi_{S_1})R_x(-\theta_{S_1})\,,
\label{eq:T-rotation}
\end{equation}
where the rotation $R_z(\phi_{S_1})$ carries these axes about
the fixed $\boldsymbol J$ axis at the rate
$\Omega_{\rm pre}=\dot\phi_{S_1}$, so its angular velocity
has a component $\Omega_{\rm pre}\cos\theta_{S_1}$
along $\boldsymbol S_1$. The change in $\theta_{S_1}$
corresponds to rotation about an axis perpendicular to
$\boldsymbol S_1$ and therefore contributes nothing to
this component. We add the rotation $R_z(\zeta)$ to
cancel the rotation of the reference axes about
$\boldsymbol S_1$. For the resulting frame
$\mathcal T R_z(\zeta)$, this condition of minimal
rotation gives~\cite{boyleGeometricApproachPrecession2011}
\begin{equation}
\begin{aligned}
\dot\zeta(t)&=-\Omega_{\rm pre}(t)\cos\theta_{S_1}(t)\,,\\
\zeta(t)&=-\int_0^t
\Omega_{\rm pre}(s)\cos\theta_{S_1}(s)\,ds\,.
\end{aligned}
\label{eq:zeta-definition-main}
\end{equation}
Substituting Eqs.~(\ref{eq:Omega-pre-decomp})
and (\ref{eq:theta-S1-sine}) and integrating with
$\dot\psi_\chi=\Omega_\chi$ gives

\begin{widetext}
\begin{equation}
\begin{aligned}
\zeta(t)\simeq{}&\zeta_0-\left[\bar c_{S_1}\Phi_1^S
+\frac{G_{c_{S_1}}\Phi_2^S}{2}
+(\bar c_{S_1}-1)\Phi_3^S\sqrt{1-H_4^2}
+(\bar c_{S_1}+1)\Phi_4^S\sqrt{1-H_5^2}
\right]t\\
&+\frac{\bar c_{S_1}\Phi_2^S+G_{c_{S_1}}\Phi_1^S}
{\Omega_\chi}\cos\psi_\chi(t)
+\frac{G_{c_{S_1}}\Phi_2^S}{4\Omega_\chi}\sin\!\bigl(2\psi_\chi(t)\bigr)\\
&-\frac{2\Phi_3^S}{\Omega_\chi}\arctan\!\left[
\frac{H_4+\tan\!\bigl(\psi_\chi(t)/2\bigr)}{\sqrt{1-H_4^2}}\right]
+\frac{2\Phi_4^S}{\Omega_\chi}\arctan\!\left[
\frac{H_5+\tan\!\bigl(\psi_\chi(t)/2\bigr)}{\sqrt{1-H_5^2}}\right]\,.
\end{aligned}
\label{eq:zeta-analytic}
\end{equation}
\end{widetext}
The initial condition $\zeta(0)=0$ fixes $\zeta_0$, as for the integration
constant in Eq.~(\ref{eq:phi-S1}). The Full and SO2 models each use
their own coefficients in Eq.~(\ref{eq:zeta-analytic}), with
$\Phi_2^{\rm SO2}=0$ for SO2. In the SO1 model the spin precesses
uniformly at a fixed angle to $\boldsymbol J_1$. In the frame aligned
with $\boldsymbol J_1$, Eq.~(\ref{eq:zeta-definition-main}) thus gives
$\zeta_{J_1}^{\rm SO1}(t)=-\Omega_{\rm pre}^{\rm SO1}
\cos\theta_{S_1,J_1}^{\rm SO1}\,t$. Appendix~\ref{app:SO1-common-frame}
gives the rotation into the common inertial frame and the alignment
of the initial principal axes.

Combining this rotation with the internal motion gives the orientation
of the NS principal axes in the inertial frame,

\begin{equation}
\mathcal R=\mathcal T R_z(\zeta)R_{\rm free}\,,\qquad
R_{\rm free}=R_z(\phi)R_x(\theta)R_z(\psi)\,.
\label{eq:full-rotation}
\end{equation}

Since $R_z(\zeta)$ acts about the same axis as the first internal
Euler rotation, the waveform contains the combination $\phi+\zeta$.

\subsection{Angular velocity response and CW polarizations}
\label{subsec:waveform-harmonics}

The binary torque changes the direction of $\boldsymbol S_1$ and
perturbs the angular velocity of the NS relative to free rotation.
Since the CW amplitudes depend on the angular velocity and its time
derivative, we solve for the perturbation $\delta\Omega_\mu$ to
determine whether it contributes to the leading amplitudes of the
three waveform components. For the binaries considered here,
\begin{equation}
\max\!\left(|\Omega_{\rm pre}|,|\Omega_{\rm nut}|\right)
\ll\Omega_{\rm p}\ll\Omega_{\rm r}\,.
\label{eq:multiscale-hierarchy}
\end{equation}

The direction of $\boldsymbol S_1$ changes little during one cycle of
internal free precession. We therefore expand about the free motion
of the isolated triaxial NS and use the precession and nutation of
$\boldsymbol S_1$ as the forcing in the Euler equations. In the
inertial frame,

\begin{subequations}
\begin{align}
\boldsymbol\Omega_{\rm pre}
&=\Omega_{\rm pre}\hat{\boldsymbol e}_z\,,
\label{eq:Omega-pre-waveform-main}\\
\boldsymbol\Omega_{\rm nut}
&=\Omega_{\rm nut}\left(\cos\phi_{S_1}\hat{\boldsymbol e}_x
+\sin\phi_{S_1}\hat{\boldsymbol e}_y\right)\,,
\label{eq:Omega-nut-vector-main}\\
\frac{d\boldsymbol S_1}{dt}
&=(\boldsymbol\Omega_{\rm pre}+\boldsymbol\Omega_{\rm nut})
\times\boldsymbol S_1\,.
\label{eq:S1-pre-nut-main}
\end{align}
\end{subequations}
The sum of these two external angular velocities has principal-axis components
\begin{equation}
\begin{aligned}
\upvarpi_\mu={}&\Omega_{\rm nut}
\left(\cos\phi_{S_1}\mathcal R_{x\mu}
+\sin\phi_{S_1}\mathcal R_{y\mu}\right)\\
&+\Omega_{\rm pre}\mathcal R_{z\mu}\,.
\end{aligned}
\label{eq:upvarpi-projection-main}
\end{equation}
Only the component of this sum perpendicular to $\boldsymbol S_1$
contributes to $d\boldsymbol S_1/dt$. The angular velocity of the
NS principal axes also includes their internal rotation and follows
from $\mathcal R^T\dot{\mathcal R}$.
With $S_\mu=I_\mu\omega_\mu$, we define
$\Delta_1=I_2-I_3$, $\Delta_2=I_3-I_1$, and
$\Delta_3=I_1-I_2$. The Euler equations are
\begin{subequations}
\begin{align}
\frac{d\omega_1}{dt}
&=
\frac{\Delta_1}{I_1}\omega_2\omega_3
+\frac{1}{I_1}(\upvarpi_2I_3\omega_3-\upvarpi_3I_2\omega_2)\,,
\label{eq:euler-omega1-main}
\\
\frac{d\omega_2}{dt}
&=
\frac{\Delta_2}{I_2}\omega_3\omega_1
+\frac{1}{I_2}(\upvarpi_3I_1\omega_1-\upvarpi_1I_3\omega_3)\,,
\label{eq:euler-omega2-main}
\\
\frac{d\omega_3}{dt}
&=
\frac{\Delta_3}{I_3}\omega_1\omega_2
+\frac{1}{I_3}(\upvarpi_1I_2\omega_2-\upvarpi_2I_1\omega_1)\,.
\label{eq:euler-omega3-main}
\end{align}
\end{subequations}

Taking the free precession of the isolated NS as the reference
motion, we write the angular velocity in the binary as

\begin{equation}
\omega_\mu=\Omega_{\mu,\rm rb}+\delta\Omega_\mu\,.
\label{eq:SA-angular-velocity-components-main}
\end{equation}

For $|m_{\rm rb}|\ll1$ the leading internal motion is

\begin{equation}
\boldsymbol\Omega_{\rm rb}
\simeq\left(a\cos\Phi_{\rm p},a\sin\Phi_{\rm p},b\right)\,,
\label{eq:Omega-leading}
\end{equation}
with the Jacobi period retained in $\Phi_{\rm p}$.
We keep terms linear in $\delta\Omega_\mu$ and retain the particular
response to the external precession and nutation. This choice
matches the initial angular velocity relative to the frame
$\mathcal T R_z(\zeta)$ to the internal reference motion
$\boldsymbol\Omega_{\rm rb}$ used in Eq.~(\ref{eq:full-rotation}).
We integrate with $\Omega_{\rm pre}$, $\Omega_{\rm nut}$,
and $\theta_{S_1}$ held fixed, thereby neglecting amplitude
corrections involving $\dot\Omega_{\rm pre}$,
$\dot\Omega_{\rm nut}$, $\Omega_{\rm nut}\Omega_{\rm pre}$,
and $\Omega_{\rm nut}^2$.
Their slow time dependence is restored in the resulting expressions.

The driving terms use the rotation matrix through $O(\gamma)$.
We retain contributions proportional to
$\Omega_{\rm pre}/\Omega_{\rm r}$ and
$\Omega_{\rm nut}/\Omega_{\rm r}$, while discarding
$O(\gamma\kappa_c)$, $O(\kappa_c^2)$,
$O(\kappa_c\Omega_{\rm pre}/\Omega_{\rm r})$,
$O(\kappa_c\Omega_{\rm nut}/\Omega_{\rm r})$, and higher orders.
The resulting components are
\begin{subequations}
\begin{align}
\delta\Omega_1(t)
&\simeq-\sin\theta_{S_1}(t)\Omega_{\rm pre}(t)
\cos[\Phi_{\rm r}(t)+\zeta(t)]
\nonumber\\
&\quad-\Omega_{\rm nut}(t)\sin[\Phi_{\rm r}(t)+\zeta(t)]\,,
\label{eq:delta-Omega1-main}
\displaybreak[0]\\
\delta\Omega_2(t)
&\simeq\sin\theta_{S_1}(t)\Omega_{\rm pre}(t)
\sin[\Phi_{\rm r}(t)+\zeta(t)]
\nonumber\\
&\quad-\Omega_{\rm nut}(t)\cos[\Phi_{\rm r}(t)+\zeta(t)]\,,
\label{eq:delta-Omega2-main}
\displaybreak[0]\\
\delta\Omega_3(t)
&\simeq\gamma\sin\theta_{S_1}(t)\Omega_{\rm pre}(t)
\nonumber\\
&\quad\times\cos[\Phi_{\rm r}(t)+\Phi_{\rm p}(t)+\zeta(t)]
\nonumber\\
&\quad+\gamma\Omega_{\rm nut}(t)
\sin[\Phi_{\rm r}(t)+\Phi_{\rm p}(t)+\zeta(t)]\,.
\label{eq:delta-Omega3-main}
\end{align}
\end{subequations}
To the retained order, these expressions coincide with the
projection onto the principal axes of the transverse angular
velocity of the frame $\mathcal T R_z(\zeta)$ in
Eq.~(\ref{eq:full-rotation}). In obtaining them, we have used
$b/\Omega_{{\rm r},0}\simeq1$ and
$b/(\Omega_{{\rm r},0}+\Omega_{{\rm p},0})\simeq1$.
The neglected fractional amplitude corrections are of order
$\gamma^2$ or $\Omega_{{\rm p},0}/\Omega_{{\rm r},0}$ and multiply
terms already proportional to an external precession or nutation rate.

Each term in the response $\delta\Omega_\mu$ carries an explicit
precession or nutation rate. We therefore use the internal rotation
to evaluate the leading amplitudes and retain the accumulated angle
$\zeta$ when projecting the quadrupole onto the observer basis.
In this projection, $\mathcal R_{j\mu}$ gives the orientation of
each principal axis, while $A_{\mu\nu}$ contains the angular velocity
and its time derivative.

For a rotation matrix $\mathcal R$ generated by the angular velocity
$\boldsymbol\omega$, differentiating the inertia tensor gives
\begin{equation}
\ddot I_{jk}=\mathcal R_{j\mu}\mathcal R_{k\nu}A_{\mu\nu}\,,
\label{eq:I-ddot-A}
\end{equation}
with
\begin{equation}
\begin{aligned}
A_{\mu\nu}={}&-2|\boldsymbol\omega|^2I_{\mu\nu}\\
&+\left(\varepsilon_{\delta\gamma\mu}\dot\omega_\delta
+\omega_\gamma\omega_\mu\right)I_{\gamma\nu}\\
&+\left(\varepsilon_{\delta\gamma\nu}\dot\omega_\delta
+\omega_\gamma\omega_\nu\right)I_{\mu\gamma}\\
&+2\varepsilon_{\delta\gamma\mu}\varepsilon_{\eta\chi\nu}
\omega_\delta\omega_\eta I_{\gamma\chi}\,,
\end{aligned}
\label{eq:Amunu}
\end{equation}
where Latin indices denote inertial axes, Greek indices denote
principal axes, and repeated indices are summed.
The mass quadrupole satisfies
\[
\mathcal I_{jk}=-I_{jk}+\frac13\delta_{jk}\operatorname{Tr}I\,,
\]
whose trace term has vanishing time derivatives for fixed principal
inertias. The leading quadrupole radiation therefore follows from
$\ddot{\mathcal I}_{jk}=-\ddot I_{jk}$, as in the rigid-body CW
construction of
Refs.~\cite{zimmermannGravitationalWavesRotating1980,fengEffectsSpinorbitCoupling2023}.
Using the observer basis in Eq.~(\ref{eq:observer-basis}),
the polarization tensors are
\begin{equation}
\begin{aligned}
\boldsymbol e_+&=\hat{\boldsymbol v}\otimes\hat{\boldsymbol v}
-\hat{\boldsymbol w}\otimes\hat{\boldsymbol w}\,,\\
\boldsymbol e_\times&=\hat{\boldsymbol v}\otimes\hat{\boldsymbol w}
+\hat{\boldsymbol w}\otimes\hat{\boldsymbol v}\,.
\end{aligned}
\label{eq:polarization-tensor-definitions}
\end{equation}
They satisfy $\boldsymbol e_A:\boldsymbol e_B=2\delta_{AB}$.
Let $v_\mu=v_j\mathcal R_{j\mu}$
and $w_\mu=w_j\mathcal R_{j\mu}$ denote
the components of the observer basis along the NS principal axes.
Contracting the second derivative of the mass quadrupole with the
polarization tensors gives
\begin{subequations}
\label{eq:CW-source-polarizations}
\begin{align}
h_+ &\simeq-\frac{G}{c^4D}(v_\mu v_\nu-w_\mu w_\nu)A_{\mu\nu}\,,
\label{eq:CW-source-plus}\\
h_\times &\simeq-\frac{2G}{c^4D}v_\mu w_\nu A_{\mu\nu}\,.
\label{eq:CW-source-cross}
\end{align}
\end{subequations}
Here $D$ is the source distance and all quantities are evaluated
at the emission time $t$.

Expanding the quadrupole polarizations in $\gamma$ and $\kappa_c$,
we retain three components,
\[
h_A(t)\simeq\sum_{j=1}^{3}h_A^{(j)}(t)\,,\qquad A\in\{+,\times\}\,,
\]
with amplitudes of orders $\gamma$, $\kappa_c$, and $\gamma^2$,
respectively. We evaluate the intrinsic amplitude factors at the
initial NS configuration. The angular coefficients depend on
$\theta_{S_1}(t)$ and $\phi_{S_1}(t)$ for each model.

The three phase combinations are
\begin{equation}
\begin{aligned}
\Psi_1 &= \Phi_{\rm r}+\Phi_{\rm p}+\zeta\,,\\
\Psi_2 &= 2(\Phi_{\rm r}+\zeta)\,,\\
\Psi_3 &= 2(\Phi_{\rm r}+\Phi_{\rm p}+\zeta)\,.
\end{aligned}
\label{eq:zeta-three-carriers}
\end{equation}

The three components have the same dependence on the instantaneous angles as
in Ref.~\cite{fengEffectsSpinorbitCoupling2023}. Their time dependence
here follows from the evolution of $\boldsymbol S_1$ in
Sec.~\ref{sec:spin-evolution} and the phases derived above.
\begin{widetext}
\noindent\begin{minipage}{\linewidth}
The first component is
\begin{subequations}
\label{eq:CW-first-component}
\begin{align}
h_+^{(1)}(t)
\simeq{}&\frac{Gb^2I_3\epsilon\gamma}{4c^4D}
\Bigl\{
\cos\Psi_1
\Bigl[
\sin(2\theta_{S_1})
\bigl\{
6\sin^2\iota-(3+\cos2\iota)\cos(2\phi_{S_1})
\bigr\}
\nonumber\\
&\qquad\qquad
+4\sin(2\iota)\cos(2\theta_{S_1})\cos\phi_{S_1}
\Bigr]
\nonumber\\
&\qquad
+2\sin\Psi_1
\Bigl[
(3+\cos2\iota)\sin\theta_{S_1}\sin(2\phi_{S_1})
-2\sin(2\iota)\cos\theta_{S_1}\sin\phi_{S_1}
\Bigr]
\Bigr\}\,,
\label{eq:CW-first-plus}
\\[1ex]
h_\times^{(1)}(t)
\simeq{}&\frac{Gb^2I_3\epsilon\gamma}{c^4D}
\Bigl\{
\cos\Psi_1
\Bigl[
2\sin\iota\cos(2\theta_{S_1})\sin\phi_{S_1}
-\cos\iota\sin(2\theta_{S_1})\sin(2\phi_{S_1})
\Bigr]
\nonumber\\
&\qquad
+2\sin\Psi_1
\Bigl[
\sin\iota\cos\theta_{S_1}\cos\phi_{S_1}
-\cos\iota\sin\theta_{S_1}\cos(2\phi_{S_1})
\Bigr]
\Bigr\}\,.
\label{eq:CW-first-cross}
\end{align}
\end{subequations}
\end{minipage}\par
\noindent\begin{minipage}{\linewidth}
The second component is
\begin{subequations}
\begin{align}
h_+^{(2)}(t)
\simeq{}&-\frac{4Gb^2 I_3\epsilon\kappa_c}{c^4D}
\Bigl\{
\cos\Psi_2
\Bigl[(3+\cos2\iota)(3+\cos2\theta_{S_1})\cos(2\phi_{S_1})
\nonumber\\
&\qquad
+4\sin(2\iota)\sin(2\theta_{S_1})\cos\phi_{S_1}
+12\sin^2\iota\sin^2\theta_{S_1}\Bigr]
\nonumber\\
&\qquad
-4\sin\Psi_2
\Bigl[2\sin(2\iota)\sin\theta_{S_1}\sin\phi_{S_1}
+(3+\cos2\iota)\cos\theta_{S_1}\sin(2\phi_{S_1})\Bigr]
\Bigr\}\,,
\label{eq:CW-second-plus}\\[1ex]
h_\times^{(2)}(t)
\simeq{}&-\frac{32Gb^2 I_3\epsilon\kappa_c}{c^4D}
\Bigl\{
\cos\Psi_2
\Bigl[\cos\iota(1+\cos^2\theta_{S_1})\sin(2\phi_{S_1})
+\sin\iota\sin(2\theta_{S_1})\sin\phi_{S_1}\Bigr]
\nonumber\\
&\qquad
+2\sin\Psi_2
\Bigl[\cos\iota\cos\theta_{S_1}\cos(2\phi_{S_1})
+\sin\iota\sin\theta_{S_1}\cos\phi_{S_1}\Bigr]
\Bigr\}\,.
\label{eq:CW-second-cross}
\end{align}
\end{subequations}
\end{minipage}\par
\end{widetext}

The third component $h_+^{(3)}(t),h_\times^{(3)}(t)$ follows from the second by replacing $\Psi_2$
with $\Psi_3$ and the amplitude coefficient $\kappa_c$ with
$-\gamma^2/16$ in both polarizations.

\section{\label{sec:comparison}Conservative spin and CW comparisons}
\label{subsec:comparison-setup}

We compare Full with SO2 to isolate the effect of SS
interactions on the CWs. The comparison with SO1 also includes the
effects of omitting the companion spin and spin-down.

The emitting NS has $m_1=2M_\odot$,
$P_{{\rm spin},1}=6\,{\rm ms}$, $\kappa_{Q1}=2.5$, and
$I_3=2.0\times10^{38}\,{\rm kg\,m^2}$. We use
\begin{equation}
\epsilon=3.6\times10^{-6}\,,\quad
\gamma=\tan(0.05)\,,\quad
\kappa_c=\frac{2.8\times10^{-3}}{16(1-\epsilon)}\,.
\label{eq:comparison-rigid-body-settings}
\end{equation}
The spin magnitude $S_1$ and internal frequencies follow from the rigid-body
configuration in Sec.~\ref{sec:waveform}. In the frame aligned with
the initial orbital angular momentum, the angles of $\boldsymbol S_1$
and $\boldsymbol S_2$ at $t=0$ are
$(\theta_{LS_1},\tilde\phi_{LS_1})=(5\pi/12,0)$ and
$(\theta_{LS_2},\tilde\phi_{LS_2})=(\pi/4,\pi/10)$, where
$\theta_{LS_i}$ is the angle between $\boldsymbol L$ and
$\boldsymbol S_i$. The tilde denotes the initial azimuth measured
from the projection of $\boldsymbol S_1(0)$ onto the orbital plane,
before the common rotation of the azimuthal origin in
Appendix~\ref{app:initial-data-roots}. We evaluate the angles of $\boldsymbol S_1$ in the common inertial
frame of Eq.~(\ref{eq:inertial-frame}), whose fixed $z$ axis is
aligned with $\boldsymbol J$ of Full and SO2. For SO1, we express
$\hat{\boldsymbol S}_1$ in the same frame using Eq.~(\ref{eq:SO1-common-frame-solution}).
The observation time and viewing inclination are
\begin{equation}
T_{\rm obs}=10^7\,{\rm s}\,,\qquad \iota=\pi/4\,.
\label{eq:comparison-common-conventions}
\end{equation}

We adopt an orbital period of $P_{\rm orb}=120\,{\rm s}$ for both systems. 
In the BHNS system, body 2 is a BH with $m_2=23M_\odot$, $\chi_2=0.4$, and 
$\kappa_{Q2}=1$. We set the source distance to $D=10^5\,{\rm pc}$. In the 
DNS system, the companion is a slowly spinning NS with $m_2=1.4M_\odot$, 
$P_{{\rm spin},2}=1\,{\rm s}$, and $\kappa_{Q2}=5$. We adopt 
$I_{3,{\rm n}}\simeq I_3(m_2/m_1)^{5/3}$ for its moment of inertia and set $D=1\,{\rm kpc}$.

The Newtonian orbital separations of the BHNS and DNS systems are approximately
$10^8\,{\rm m}$ and $5\times10^7\,{\rm m}$, respectively. For a radius of
$12\,{\rm km}$ and a quadrupolar tidal Love number of $0.1$, the
quadrupole eigenvalue difference in the nonresonant equilibrium tide
of body 1 is approximately $(4$--$9)\times10^{-12}I_3$.
This is about three orders of magnitude smaller than $I_2-I_1$,
so we neglect tidal deformation in this approximation~\cite{
flanaganConstrainingTidalLove2008}.

We compare the waveforms over \([0,T]\), using the unweighted inner product
\[
\langle h_1,h_2\rangle_T
=\int_0^T h_1(t)h_2(t)\,dt\,.
\]
For \(\boldsymbol h=(h_+,h_\times)\), we define
\[
\langle\boldsymbol h_1,\boldsymbol h_2\rangle_T
=\sum_{A\in\{+,\times\}}\langle h_{1A},h_{2A}\rangle_T\,.
\]

With each polarization given by the sum of its three components,
$h_A=\sum_{j=1}^{3}h_A^{(j)}$, we define the mismatch for either
scalar waveforms or polarization pairs as
\begin{equation}
\mathcal M_T(h_1,h_2;\phi_c)
=1-
\frac{
\langle h_1,h_{2,\phi_c}\rangle_T
}{
\sqrt{
\langle h_1,h_1\rangle_T
\langle h_{2,\phi_c},h_{2,\phi_c}\rangle_T
}}\,.
\label{eq:comparison-mismatch}
\end{equation}

To account for the unknown initial rotational phase, we form
$h_{2,\phi_c}$ by shifting $\Phi_{\rm r}\to\Phi_{\rm r}+\phi_c$
in Eq.~(\ref{eq:zeta-three-carriers}), which shifts $\Psi_1$ by
$\phi_c$ and $\Psi_2,\Psi_3$ by $2\phi_c$.
We choose $\phi_c\in[0,2\pi)$ to minimize
Eq.~(\ref{eq:comparison-mismatch}) for the polarization pair over
$[0,T]$, with all other parameters held fixed.
This minimum gives the joint mismatch, including cross terms
between components, and we use the same minimizing phase for
each individual component.

\begin{figure*}[t]
\centering
\subfloat[Full--SO1]{%
\includegraphics[width=0.485\textwidth]{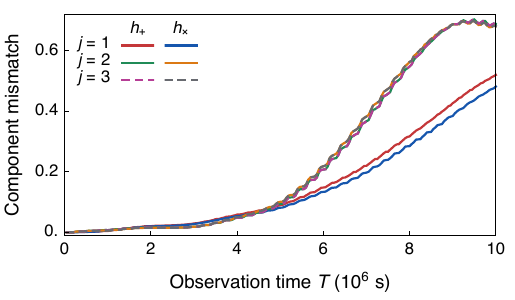}%
\label{fig:mismatch-SO1-aligned}}
\hfill
\subfloat[Full--SO2]{%
\includegraphics[width=0.485\textwidth]{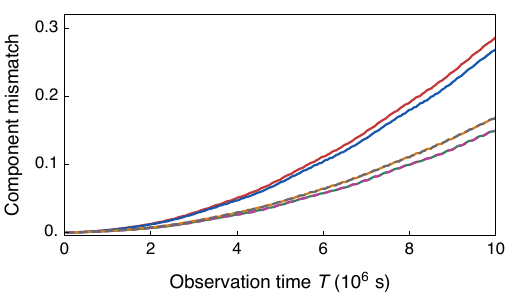}%
\label{fig:mismatch-SO2-aligned}}
\caption{\label{fig:comparison-mismatch-evolution}Cumulative mismatches for the three CW components
emitted by the spinning NS in the BHNS system. Panels (a) and (b) compare
Full with SO1 and SO2, respectively. The binary has $P_{\rm orb}=120\,{\rm s}$, $m_1=2M_\odot$,
$P_{{\rm spin},1}=6\,{\rm ms}$, $m_2=23M_\odot$, and $\chi_2=0.4$.
Full includes SO and SS interactions. SO2 retains both spins with SO
coupling alone and uses the same treatment of NS spin-down as Full. SO1 keeps only
$\boldsymbol S_1$ in the SO dynamics and holds the internal frequencies
constant. Each component uses the phase that minimizes the joint mismatch
over $[0,T]$ in Eq.~(\ref{eq:comparison-mismatch}). For $h_+$ and
$h_\times$, respectively, the curves are red and blue for $j=1$, green
and orange for $j=2$, and dashed magenta and gray for $j=3$.}
\end{figure*}

Figure~\ref{fig:comparison-mismatch-evolution}\subref{fig:mismatch-SO1-aligned}
shows that, at $T_{\rm obs}=10^7\,{\rm s}$, the Full--SO1 mismatch
is larger for the second and third CW components than for the first
in both polarizations, while the joint mismatch reaches $0.50$.
This ordering arises because the spin-down phase omitted in SO1
provides the dominant contribution to the accumulated carrier phase
differences and enters $\Psi_2$ and $\Psi_3$ with twice the
coefficient of $\Psi_1$ in Eq.~(\ref{eq:zeta-three-carriers}).
The second and third components therefore accumulate larger phase
differences and have larger mismatches for this system.

For Full--SO2, however,
Fig.~\ref{fig:comparison-mismatch-evolution}\subref{fig:mismatch-SO2-aligned}
shows that the first component has the largest mismatch in both
polarizations, and the joint mismatch reaches $0.28$.
Here the mismatch is driven mainly by the SS contribution to the
spin azimuth, which differs by up to $0.84\,{\rm rad}$, so the
component ordering follows from their different dependence on
$\phi_{S_1}$ in
Eqs.~(\ref{eq:CW-first-plus})--(\ref{eq:CW-second-cross}).

For the adopted parameters, terms proportional to
$\sin(2\phi_{S_1})$ or $\cos(2\phi_{S_1})$ contribute
$\sim60\%$ of the power in the first component. By contrast,
$\sim70\%$ of the power in the second and third components comes
from terms that are independent of $\phi_{S_1}$ or proportional
to $\sin\phi_{S_1}$ or $\cos\phi_{S_1}$.
An azimuthal difference $\Delta\phi_{S_1}$ changes the arguments
of the terms at $2\phi_{S_1}$ by $2\Delta\phi_{S_1}$, compared
with $\Delta\phi_{S_1}$ for those at $\phi_{S_1}$, while the
terms independent of $\phi_{S_1}$ are unaffected by this shift.
The first component is therefore more sensitive to the accumulated
azimuthal difference, which accounts for its larger mismatch.
In both comparisons, the second and third components give nearly
coincident mismatch curves for a given polarization because they
share the same angular modulation and the same coefficient of
$\Phi_{\rm r}+\zeta$ in their carrier phases.

\begin{figure}[!t]
\centering
\includegraphics[width=\columnwidth]{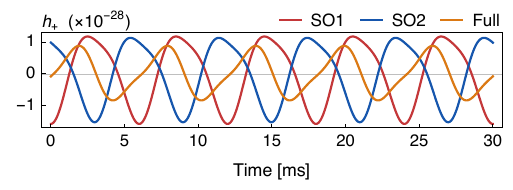}\par
\vspace{0.5em}
\includegraphics[width=\columnwidth]{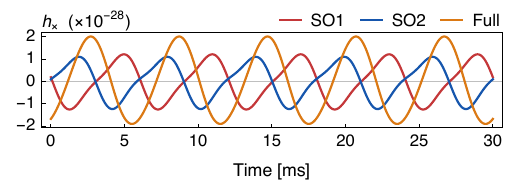}
\caption{\label{fig:waveform-comparison}CW polarizations $h_+$ (top) and $h_\times$ (bottom)
from the spinning NS in the BHNS system during the
final $30\,{\rm ms}$ of $T_{\rm obs}=10^7\,{\rm s}$, with time
measured from the start of this interval. SO1 (red) uses SO coupling
for $\boldsymbol S_1$ alone and constant internal frequencies.
SO2 (blue) retains both spins and includes SO coupling and NS spin-down.
Full (orange) also includes SS interactions. All curves use $\phi_c=0$.}
\end{figure}

The same azimuthal shift also changes the orientation of
$\boldsymbol S_1$ relative to the observer, altering both its
inclination to the line of sight and the direction of its
projection onto the sky. Through the quadrupole projections in
Eqs.~(\ref{eq:CW-source-plus}) and (\ref{eq:CW-source-cross}),
this change in viewing geometry modifies the amplitudes of the
two polarizations. During the final $30\,{\rm ms}$ shown in
Fig.~\ref{fig:waveform-comparison}, the orientation reached in
Full gives a weaker projection in $h_+$ and a stronger projection
in $h_\times$ than in SO2, producing the smaller $h_+$ amplitude
and larger $h_\times$ amplitude seen in the figure.
Repeating the Full--SO2 comparison for the DNS system at the same
orbital period gives a joint mismatch of only $1.84\times10^{-5}$
over $10^7\,{\rm s}$, showing that SS has little effect on the CWs
in this configuration.

\begin{figure}[!t]
\centering
\includegraphics[width=\columnwidth]{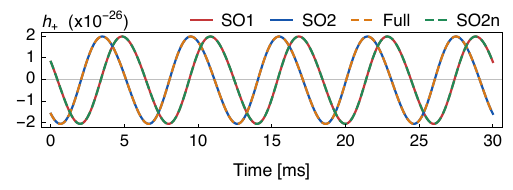}
\caption{\label{fig:DNS-spin-down-waveforms}CW polarization $h_+$ from the spinning NS
(body 1) in the DNS system during the final $30\,{\rm ms}$ of
$T_{\rm obs}=10^7\,{\rm s}$, with time measured from the start of
this interval. SO1 (solid red) keeps only
$\boldsymbol S_1$ with SO coupling and constant internal frequencies.
SO2 (solid blue) includes both spins with SO coupling and spin-down.
Full (dashed orange) also includes SS interactions and uses the same
spin-down as SO2. SO2n (dashed green) differs from SO2 only by
omitting spin-down.
All curves use $\phi_c=0$.}
\end{figure}

Although SS has little effect on the CWs in the DNS system, the
gradual slowing of the emitting NS accumulates a substantial shift
in rotational phase over the observation. We examine this shift by
comparing SO2 and SO2n, which share the same binary spin evolution
and differ only in whether spin-down is included. In the final
$30\,{\rm ms}$ of the DNS observation, the peaks of $h_+$ in Full
and SO2 remain close in time. Removing spin-down shifts the SO2n
peaks close to those of SO1, producing the two groups visible in
Fig.~\ref{fig:DNS-spin-down-waveforms}. The separation of the SO2
and SO2n peaks shows the phase shift accumulated through spin-down
over $10^7\,{\rm s}$ in the DNS system.

\begin{figure}[!t]
\centering
\includegraphics[width=\linewidth]{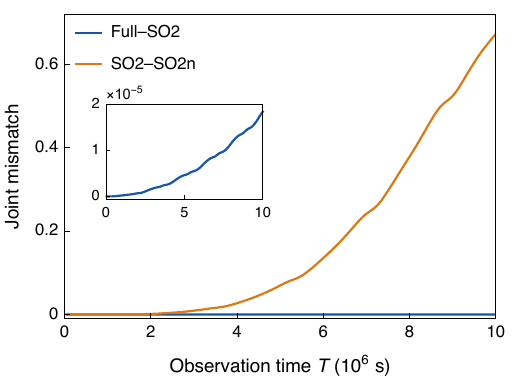}
\caption{\label{fig:DNS-phase-comparisons}
Cumulative joint mismatches for CWs from the spinning NS in the DNS
system over $10^7\,{\rm s}$.
Full--SO2 (blue) isolates the effect of SS interactions with the same
spin-down prescription in both models. SO2--SO2n (orange) isolates the
effect of spin-down with the same binary spin evolution in both models.
The inset shows the Full--SO2 curve on an expanded vertical scale.}
\end{figure}

Figure~\ref{fig:DNS-phase-comparisons} shows how the joint mismatches
accumulate over the full DNS observation.
At $T_{\rm obs}$, the Full--SO1, Full--SO2n, and SO2--SO2n mismatches
all round to $0.67$. Omitting spin-down from SO2 thus reproduces
the large mismatch with Full found for SO1.
For comparison, applying the same spin-down test to the BHNS system
raises the mismatch with Full from $0.28$ for SO2 to $0.66$ for
SO2n. Comparing SO2 directly with SO2n gives $0.67$.

\section{\label{sec:conclusion}Discussion and conclusions}

We have extended the rigid-body CW construction of
Ref.~\cite{fengEffectsSpinorbitCoupling2023} to include modulation by 
SS interactions in compact binaries.
Using the conservative spin dynamics and projection method of
Ref.~\cite{lahayeEfficientFullyPrecessing2023}, we reconstruct
$\hat{\boldsymbol S}_1$ and combine it with the internal
rotation of the NS to derive the three leading CW components.
In deriving these components, we solve perturbatively for the change
$\delta\Omega_\mu$ in the NS angular velocity. Its contributions to
the waveform amplitudes are proportional to the external precession
or nutation rate and thus fall beyond the orders retained in the
waveform comparisons.

SS interactions change the polar and azimuthal angles of
$\boldsymbol S_1$, which modulate the amplitudes of the three CW
components in $h_+$ and $h_\times$. In extending the waveform
construction of Ref.~\cite{fengEffectsSpinorbitCoupling2023}, we
explicitly include the rotation of the reference axes about
$\boldsymbol S_1$ through the angle $\zeta$ derived in
Eqs.~(\ref{eq:zeta-definition-main}) and (\ref{eq:zeta-analytic}).
In addition to accounting for this previously omitted rotation,
we include the effect of spin-down through a quadratic
correction to the internal rotational phase $\Phi_{\rm r}$.

We assess the SS effects by comparing Full with SO2, which
retains both spins and uses the same initial angular momenta and
treatment of spin-down.
For SO1, we retain the SO dynamics with only $\boldsymbol S_1$
and the constant internal frequencies used in the circular-orbit
construction of Ref.~\cite{fengEffectsSpinorbitCoupling2023},
while supplementing that construction with the rotation through
$\zeta$ required by minimal rotation.
We then express its rotation matrix in the common inertial frame
as described in Appendix~\ref{app:SO1-common-frame}.

In the BHNS system with a $2\,{\rm min}$ orbital period and a
$23M_\odot$ black hole of dimensionless spin $0.4$, SS interactions
produce a maximum azimuthal shift of
$\sim 1\,{\rm rad}$ in the direction of $\boldsymbol S_1$ in $10^7\,{\rm s}$.
The resulting change in
precession modulation gives a joint Full--SO2 mismatch of $0.28$.
At the same orbital period, the DNS with a slowly spinning companion
gives a joint Full--SO2 mismatch of order $10^{-5}$.
The small companion spin weakens the mutual spin coupling, and the
combined SS terms produce little change in the CW over the
observation. Retaining both spins at SO order therefore suffices
to describe the binary modulation for this DNS inspiral configuration.
Omitting spin-down from SO2 raises the mismatch with Full to
$0.67$, accounting for the large mismatch found with SO1.

For the parameters of the emitting NS, spin-down reduces the
rotational frequency by a fraction of order $10^{-9}$ over
$10^7\,{\rm s}$, yet the accumulated rotational phase lags by several
radians. The quadratic rotational phase gives endpoint errors of
order $10^{-3}\,{\rm rad}$ or less in all three CW components
relative to the unexpanded Jacobi calculation. Over the same
interval, the intrinsic amplitude factors change by less than one
part in $10^6$. We can therefore evaluate them at their initial
values while retaining the angular modulation due to the evolving
direction of $\boldsymbol S_1$.

By comparing waveforms with the same initial angular momenta and
the same treatment of spin-down, we have quantified how SS
interactions affect waveform agreement in the BHNS and DNS systems.
Our results for circular orbits of fixed separation provide a
reference for following the same binaries as their orbits evolve.
Specifically, we could include orbital decay and eccentricity in
the spin dynamics and examine how the SS contribution to the
mismatch accumulates during the inspiral.

In the present calculation, a
triaxial rigid body with fixed principal moments of inertia gives
us an explicit description of the internal NS rotation. We could
extend this description to an elastic crust coupled to a fluid or
superfluid interior and determine how the evolution of the
deformation and the damping of free precession change the relative
amplitudes of the CW components.

The comparison of the two source
polarizations already shows that SS interactions can appreciably
affect the CW signal, as we find in the BHNS system. Using the
detector responses and noise spectra of Cosmic Explorer and the
Einstein Telescope, we could extend this comparison to signal
recovery and parameter estimation, and examine correlations among
the companion spin, the NS quadrupole properties, and the source
geometry.
We will investigate these extensions in future work.

\begin{acknowledgments}
Y.W. gratefully acknowledges support from the National Key Research and Development Program of China (No.~2023YFC2206702 and No.~2022YFC2205201), the National Natural Science Foundation of China (NSFC) under Grant No. 12673046, and the Major Science and Technology Program of Xinjiang Uygur Autonomous Region (No.~2022A03013-4). 
T.L. is supported by the Talent Introduction Reform and Development Subsidy of Yangtze University under Grant No. \,80210038.
W.-F.F. acknowledges support from the NSFC under
Grants No.~12605086 and No.~12447109. 
\end{acknowledgments}

\section*{Data Availability}
The analysis code and processed numerical products are available from the corresponding author upon reasonable request.

\appendix
\section{\label{app:auxiliary}Conservative spin evolution}

This appendix gives the spin-projection coefficients and their
cycle averages, the reduced polynomial and its roots, and the
coefficients used to reconstruct the spin angles.
The solution of the SO1 model and its expression in the common inertial frame
are collected in Appendix~\ref{app:SO1-common-frame}.

\subsection{\label{app:projection-averaging}Spin-projection coefficients and cycle averaging}

The coefficients in Eqs.~(\ref{eq:delta-chi-dot}) and
(\ref{eq:chi-eff-dot}) of Sec.~\ref{subsec:chi-delta-relation}
relate the evolution of the two spin projections. Their cycle averages
fix the slope in Eq.~(\ref{eq:chi-delta-linear}) for the Full model.
In the dimensional variables used here, the Full model projection
coefficients of Ref.~\cite{lahayeEfficientFullyPrecessing2023}
are
\begin{subequations}
\begin{align}
A_{\delta\chi}
&=
1-\frac{\eta M^2}{L}\frac{\kappa_{Q1}+\kappa_{Q2}+2}{4}\chi_{\mathrm{eff}}
\nonumber\\
&\quad
+\frac{\eta M^2}{L}\frac{\kappa_{Q2}-\kappa_{Q1}}{4}\delta\chi\,,
\label{eq:A-delta-chi}
\\
A_{\chi_{\mathrm{eff}}}
&=
\frac{\eta M^2}{L}\frac{\kappa_{Q1}-\kappa_{Q2}}{4}\chi_{\mathrm{eff}}
\nonumber\\
&\quad
+\frac{\eta M^2}{L}\frac{\kappa_{Q1}+\kappa_{Q2}-2}{4}\delta\chi\,.
\label{eq:A-chi-eff}
\end{align}
\end{subequations}
Averaging either coefficient over a cycle is therefore equivalent
to evaluating it at the corresponding projection means.
To determine $N_0,N_1$, we use the initial estimates in
Appendix~\ref{app:initial-data-roots}.

After solving the reduced cubic, the mean coefficient used in
Eq.~(\ref{eq:psi-frequency}) is evaluated at the means of the
final sinusoidal reconstruction:
$A_{\delta\chi}\bigl(\langle\delta\chi\rangle,
\langle\chi_{\rm eff}\rangle\bigr)$.
The precession coefficients in
Appendix~\ref{app:precession-coefficients} likewise use these
reconstructed means and signed amplitudes. The previously
determined $N_0,N_1$ remain fixed.

The ordering used in Sec.~\ref{subsec:chi-delta-relation} is
$\max(|G_{\delta\chi}|,|G_{\chi_{\mathrm{eff}}}|)
\ll\max(|\langle\delta\chi\rangle|,|\langle\chi_{\mathrm{eff}}\rangle|)
\ll L/M^2$.
For fixed finite quadrupole coefficients,
Eqs.~(\ref{eq:A-delta-chi}) and (\ref{eq:A-chi-eff}) give a
variation of $A_{\delta\chi}$ set by $M^2/L$ times these
oscillation amplitudes, and
\begin{equation}
\max_t\left|\frac{A_{\chi_{\mathrm{eff}}}}{A_{\delta\chi}}\right|
=O\!\left[\frac{M^2}{L}
\max\!\left(|\langle\delta\chi\rangle|,
|\langle\chi_{\mathrm{eff}}\rangle|\right)\right]\ll1\,.
\label{eq:chi-slow-criterion}
\end{equation}
The maximum is taken over one spin-projection cycle.
This ordering motivates averaging $A_{\delta\chi}$ and treating
the change in $\chi_{\rm eff}$ as smaller than that in
$\delta\chi$.

For SO2, the projection coefficients reduce to
\[
A_{\delta\chi}^{\rm SO2}=\frac76\,,\qquad
A_{\chi_{\rm eff}}^{\rm SO2}=-\frac{\delta\mu}{6}\,.
\]
Their constant ratio gives the exact relation
$\chi_{\rm eff}=N_0^{\rm SO2}+N_1^{\rm SO2}\delta\chi$, with
\[
N_1^{\rm SO2}=-\frac{\delta\mu}{7}\,,\qquad
N_0^{\rm SO2}=\chi_{\rm eff}(0)
+\frac{\delta\mu}{7}\delta\chi(0)\,.
\]

\subsection{\label{app:spin-coefficients}Spin-evolution polynomial coefficients}

The cubic governing $\delta\chi$ in Sec.~\ref{subsec:chi-delta-relation},
Eq.~(\ref{eq:delta-chi-eom}), follows by squaring the scalar triple
product in Eq.~(\ref{eq:delta-chi-dot}). In terms of the two spin
projections this product squared is
\begin{equation}
\left[\hat{\boldsymbol L}\cdot(\boldsymbol s_1\times\boldsymbol s_2)\right]^2
=
\frac{LM^6}{4\eta}
\left(
\delta\mu\,\delta\chi^3+B\delta\chi^2+C\delta\chi+D
\right)\,,
\label{eq:triple-product-polynomial}
\end{equation}
where $B,C,D$ depend on $\chi_{\rm eff}$. With the projections
defined by Eq.~(\ref{eq:spin-projection-scalars}), their expressions are
\begin{widetext}
\begin{subequations}
\begin{align}
B
&=\frac{1}{2\eta LM^2}
\big[
-2\eta(J^2-L^2-LM^2\chi_{\mathrm{eff}})
+\delta\mu(S_1^2-S_2^2)
-\delta\mu^2(2L^2+S_1^2+S_2^2)
\big]\,,
\label{eq:B-coefficient}
\\
C
&=\frac{1}{2\eta LM^4}
\bigg\{
(1+\delta\mu^2)M^2\chi_{\mathrm{eff}}(S_1^2-S_2^2)
+2\delta\mu
\left[
2L(J^2-L^2-LM^2\chi_{\mathrm{eff}})
-(2L+M^2\chi_{\mathrm{eff}})(S_1^2+S_2^2)
-\eta LM^4\chi_{\mathrm{eff}}^2
\right]
\bigg\}\,,
\label{eq:C-coefficient}
\\
D
&=\frac{1}{2\eta LM^6}
\bigg\{
-2(J^2-L^2-LM^2\chi_{\mathrm{eff}})
\left[
J^2-L^2-LM^2\chi_{\mathrm{eff}}
-2(S_1^2+S_2^2)
-\eta M^4\chi_{\mathrm{eff}}^2
\right]
\nonumber\\*
&\qquad
+(S_1^2-S_2^2)
\left[
\delta\mu M^4\chi_{\mathrm{eff}}^2-2(S_1^2-S_2^2)
\right]
-M^4\chi_{\mathrm{eff}}^2(S_1^2+S_2^2)
\bigg\}\,.
\label{eq:D-coefficient}
\end{align}
\end{subequations}
\end{widetext}

The coefficients $B\,$, $C\,$, $D\,$, $X_i\,$, $\tilde B\,$,
$\tilde C\,$, and $\tilde D$ are dimensionless; $L\,$, $S_i\,$,
and $J$ retain their dimensions. We use the linear relation in
Eq.~(\ref{eq:chi-delta-linear}) for Full and the exact SO2 relation
in Appendix~\ref{app:projection-averaging}. Since
$B\,$, $C\,$, and $D$ are polynomials in $\chi_{\mathrm{eff}}\,$, write
\begin{subequations}
\begin{align}
B&=B_0+B_1\chi_{\mathrm{eff}}\,,
\label{eq:B-expansion}
\\
C&=C_0+C_1\chi_{\mathrm{eff}}+C_2\chi_{\mathrm{eff}}^2\,,
\label{eq:C-expansion}
\\
D&=D_0+D_1\chi_{\mathrm{eff}}+D_2\chi_{\mathrm{eff}}^2+D_3\chi_{\mathrm{eff}}^3\,.
\label{eq:D-expansion}
\end{align}
\end{subequations}
Collecting powers of $\delta\chi$ with the corresponding $N_0,N_1$
gives the polynomial coefficients
\begin{subequations}
\begin{align}
X_0
&=D_3N_0^3+D_2N_0^2+D_1N_0+D_0\,,
\label{eq:X0}
\\
X_1
&=3D_3N_0^2N_1+C_2N_0^2+2D_2N_0N_1
\nonumber\\
&\quad+C_1N_0+D_1N_1+C_0\,,
\label{eq:X1}
\\
X_2
&=3D_3N_0N_1^2+2C_2N_0N_1+D_2N_1^2
\nonumber\\
&\quad+B_1N_0+C_1N_1+B_0\,,
\label{eq:X2}
\\
X_3
&=D_3N_1^3+C_2N_1^2+B_1N_1+\delta\mu\,.
\label{eq:X3}
\end{align}
\end{subequations}
The coefficients used to calculate $\delta\chi_-$,
$\delta\chi_+$, and $\delta\chi_3/\delta\mu$ are
\begin{equation}
\tilde B=\frac{X_2}{X_3}\delta\mu\,,\qquad
\tilde C=\frac{X_1}{X_3}\delta\mu\,,\qquad
\tilde D=\frac{X_0}{X_3}\delta\mu\,.
\label{eq:tilde-BCD}
\end{equation}
\subsection{\label{app:initial-data-roots}Initial-data reconstruction and analytic roots}

The initial spin angles in Sec.~\ref{sec:comparison} fix the
coefficients needed for the roots in Eq.~(\ref{eq:delta-chi-reduced-factorized}).
For Full we estimate $N_0,N_1$ from the initial derivatives as described
below. For SO2 they follow directly from the initial projections and
their exact linear relation in Appendix~\ref{app:projection-averaging}.
Both sets of coefficients enter the same cubic construction.

These initial angles are measured in a frame whose $z$ axis is
aligned with $\boldsymbol L$, with $\tilde\phi_{LS_1}=0$.
The common rotation angle $\alpha_L$ is the azimuth of the
projection of $\boldsymbol S_1+\boldsymbol S_2$ onto the orbital
plane, which fixes the quadrant in
\begin{equation}
\alpha_L=\arctan\!\left[
\frac{S_2\sin\theta_{LS_2}\sin\tilde\phi_{LS_2}}
     {S_1\sin\theta_{LS_1}
      +S_2\sin\theta_{LS_2}\cos\tilde\phi_{LS_2}}
\right]\,.
\label{eq:comparison-common-azimuth}
\end{equation}
The transformed initial azimuths are
\begin{subequations}
\begin{align}
\phi_{LS_1}&=\pi-\alpha_L\,,
\label{eq:phi-LS1-transform}\\
\phi_{LS_2}&=\pi+\tilde\phi_{LS_2}-\alpha_L\,.
\label{eq:phi-LS2-transform}
\end{align}
\end{subequations}
The factors of $\pi$ follow from the transformed-axis convention.
A vanishing transverse spin sum leaves this azimuthal choice
undetermined and requires a separate coordinate convention.

Following the initial-derivative construction of
Ref.~\cite{lahayeEfficientFullyPrecessing2023}, we estimate the
Full model's projection means as
\begin{subequations}
\begin{align}
\widetilde{\delta\chi}
&\simeq\left(\delta\chi-
\frac{\ddot{\delta\chi}\,\dot{\delta\chi}}
{\dddot{\delta\chi}}\right)_0\,,
\label{eq:delta-chi-mean-initial}\\
\widetilde{\chi}_{\rm eff}
&\simeq\left(\chi_{\rm eff}-
\frac{\ddot\chi_{\rm eff}\,\dot\chi_{\rm eff}}
{\dddot\chi_{\rm eff}}\right)_0\,.
\label{eq:chi-eff-mean-initial}
\end{align}
\end{subequations}
The derivatives are evaluated from the conservative spin equations
at the physical initial state.
These estimates apply when the displayed denominators are nonzero.
Substituting these estimates into Eq.~(\ref{eq:chi-delta-linear})
determines $N_0,N_1$, which enter the reduced cubic coefficients
in Eqs.~(\ref{eq:X0})--(\ref{eq:X3}).

For $\delta\mu\ne0$, we use the cubic-root construction of
Ref.~\cite{kleinEFPEEfficientFully2021}, with
\begin{subequations}
\begin{align}
q_1&=\frac{r}{M}
\left(\frac{\tilde B^2}{3}-\delta\mu\,\tilde C\right)\,,
\label{eq:q1}\\
q_2&=\left(\frac{r}{M}\right)^{3/2}
\left(\frac{2\tilde B^3}{27}
-\frac{\delta\mu\,\tilde B\tilde C}{3}
+\delta\mu^2\tilde D\right)\,.
\label{eq:q2}
\end{align}
\end{subequations}
Define $\mathcal G=-q_2/2+i\sqrt{(q_1/3)^3-(q_2/2)^2}$ and
$dY=\sqrt{r/M}\,\tilde B/3$. The roots are
\begin{subequations}
\begin{align}
Y_3&=2\sqrt{\left|\frac{q_1}{3}\right|}
\cos\!\left[\frac{\arg\mathcal G}{3}\right]\,,
\label{eq:Y3}\\
Y_\pm&=2\sqrt{\left|\frac{q_1}{3}\right|}
\cos\!\left[\frac{\arg\mathcal G\mp2\pi}{3}\right]\,,
\label{eq:Ypm}\\
\delta\chi_3&=\sqrt{\frac Mr}\,(Y_3-dY)\,,
\label{eq:delta-chi3-root}\\
\delta\chi_\pm&=\sqrt{\frac Mr}\,
\frac{Y_\pm-dY}{\delta\mu}\,.
\label{eq:delta-chipm-root}
\end{align}
\end{subequations}
For three distinct real roots on these branches,
$Y_3>Y_+>Y_-$, giving
\begin{equation}
m_\chi=\frac{Y_+-Y_-}{Y_3-Y_-}\,,\qquad 0<m_\chi<1\,.
\label{eq:jacobi-root-ordering}
\end{equation}

The roots determine the sinusoidal means and signed amplitudes
through Eqs.~(\ref{eq:delta-chi-mean-amp}) and
(\ref{eq:chi-eff-mean-amp}), and the frequency through
Eq.~(\ref{eq:psi-frequency}).
The uniform sinusoidal phase has the same period as the
reduced Jacobi motion:
\begin{equation}
\psi_\chi(t)-\psi_{\chi,0}
=\frac{\pi}{K(m_\chi)}[u_\chi(t)-u_\chi(0)]\,.
\label{eq:psi-period-map}
\end{equation}
The initial phase follows Eq.~(\ref{eq:psi-initial}), and the
sign of $\dot u_\chi$ is chosen consistently with $\Omega_\chi$.
In the transformed-angle convention,
\[
\operatorname{sgn}
\left[\hat{\boldsymbol L}\cdot
(\boldsymbol s_1\times\boldsymbol s_2)\right]_0
=
\operatorname{sgn}
[\sin\theta_{LS_1}\sin\phi_{LS_1}]_0\,.
\]

\subsection{\label{app:precession-coefficients}Precession-angle coefficients}

Section~\ref{subsec:chi-delta-relation} reconstructs the polar angle
of $\boldsymbol S_1$ from Eq.~(\ref{eq:theta-S1-sine}) and its
azimuth from Eq.~(\ref{eq:phi-S1}). The tilt coefficients have
the same form for Full and SO2, evaluated with each model's spin
projections. The precession rate entering the azimuth depends on the
torque in each model.
The mean and signed oscillation amplitude of
$\cos\theta_{S_1}(t)$ are
\begin{subequations}
\begin{align}
\bar{c}_{S_1}
&=
\frac{
J^2-L^2+S_1^2-S_2^2
-Lm_2M
(\langle\chi_{\mathrm{eff}}\rangle-\langle\delta\chi\rangle)
}{2S_1J}\,,
\label{eq:cbar-S1}
\\
G_{c_{S_1}}
&=
-\frac{Lm_2M}{2S_1J}
\left(G_{\chi_{\mathrm{eff}}}-G_{\delta\chi}\right)\,.
\label{eq:Gc-S1}
\end{align}
\end{subequations}

Before partial-fraction decomposition, the Full model precession rate is
\begin{multline}
\Omega_{\rm pre}\simeq
\frac{J}{2r^3}
\Biggl[1+
\frac{
\sum_{k=0}^{3}H_k\sin^k\psi_{\chi}
}{
(1+H_4\sin\psi_{\chi})(1+H_5\sin\psi_{\chi})
}
\Biggr]
\, .
\label{eq:Omega-pre-rational}
\end{multline}
The precession rate in Eq.~(\ref{eq:Omega-pre-decomp}) is
expressed using the auxiliary coefficients
\begin{subequations}
\begin{align}
Q_1
&=
1-\frac{y}{2}
\left[
\langle\delta\chi\rangle(\kappa_{Q1}-1)
+(\kappa_{Q1}+1)\langle\chi_{\mathrm{eff}}\rangle
\right]\,,
\\
Q_2
&=
-\frac{y}{2}
\left[
\kappa_{Q1}(G_{\delta\chi}+G_{\chi_{\mathrm{eff}}})
-G_{\delta\chi}+G_{\chi_{\mathrm{eff}}}
\right]\,,
\\
Q_3
&=
\frac{\bar c_{S_1}m_1M
(\langle\delta\chi\rangle+\langle\chi_{\mathrm{eff}}\rangle)}
{2S_1}
\nonumber\\
&\quad
-\frac{M^2(\delta\mu\langle\delta\chi\rangle
+\langle\chi_{\mathrm{eff}}\rangle)+2L}{2J}\,,
\label{eq:precession-Q3}\\
Q_4
&=
\frac{\bar c_{S_1}m_1M(G_{\delta\chi}+G_{\chi_{\mathrm{eff}}})}
{2S_1}
\nonumber\\
&\quad
+\frac{G_{c_{S_1}}m_1M
(\langle\delta\chi\rangle+\langle\chi_{\mathrm{eff}}\rangle)}
{2S_1}
\nonumber\\
&\quad
-\frac{M^2(\delta\mu G_{\delta\chi}+G_{\chi_{\mathrm{eff}}})}{2J}\,,
\\
Q_5
&=
\frac{G_{c_{S_1}}m_1M(G_{\delta\chi}+G_{\chi_{\mathrm{eff}}})}
{2S_1}\,.
\label{eq:precession-Q5}
\end{align}
\end{subequations}
The coefficients entering the numerator and denominator are then
\begin{subequations}
\begin{align}
H_0
&=
-\frac{3LM}{Jm_1(1-\bar c_{S_1}^{\,2})}Q_1Q_3\,,
\\
H_1
&=
-\frac{3LM}{Jm_1(1-\bar c_{S_1}^{\,2})}(Q_1Q_4+Q_2Q_3)\,,
\\
H_2
&=
-\frac{3LM}{Jm_1(1-\bar c_{S_1}^{\,2})}(Q_2Q_4+Q_1Q_5)\,,
\\
H_3
&=
-\frac{3LM}{Jm_1(1-\bar c_{S_1}^{\,2})}Q_2Q_5\,,
\\
H_4
&=
-\frac{G_{c_{S_1}}}{1-\bar c_{S_1}}\,,\qquad
H_5=
\frac{G_{c_{S_1}}}{1+\bar c_{S_1}}
\,.
\label{eq:precession-H45}
\end{align}
\end{subequations}

In terms of these quantities, the remaining coefficients in
Eq.~(\ref{eq:Omega-pre-decomp}) are
\begin{subequations}
\begin{align}
\Phi_1^S
&=
\frac{J}{2r^3}
\left[
1+\frac{H_2H_4H_5-H_3(H_4+H_5)}{H_4^2H_5^2}
\right]\,,
\label{eq:Phi1S}
\\
\Phi_2^S
&=
\frac{J}{2r^3}\frac{H_3}{H_4H_5}\,,
\label{eq:Phi2S}
\\
\Phi_3^S
&=
\frac{J}{2r^3}
\frac{H_0H_4^3-H_1H_4^2+H_2H_4-H_3}
{(H_4-H_5)H_4^2\sqrt{1-H_4^2}}\,,
\label{eq:Phi3S}
\\
\Phi_4^S
&=
\frac{J}{2r^3}
\frac{H_0H_5^3-H_1H_5^2+H_2H_5-H_3}
{(H_5-H_4)H_5^2\sqrt{1-H_5^2}}\,.
\label{eq:Phi4S}
\end{align}
\end{subequations}

For SO2, the roots of the SO2 cubic give the mean and amplitude of
$\delta\chi$ in Eq.~(\ref{eq:delta-chi-mean-amp}). The exact linear
relation in Appendix~\ref{app:projection-averaging} then gives those
of $\chi_{\rm eff}$ through Eq.~(\ref{eq:chi-eff-mean-amp}).
These SO2 projections determine $\bar c_{S_1}$ and $G_{c_{S_1}}$
in Eqs.~(\ref{eq:cbar-S1}) and (\ref{eq:Gc-S1}), and hence
$Q_3,Q_4,Q_5$ in Eqs.~(\ref{eq:precession-Q3})--(\ref{eq:precession-Q5})
and $H_4,H_5$ in Eq.~(\ref{eq:precession-H45}).

The SO2 torque on $\boldsymbol S_1$ is proportional to
$\boldsymbol L\times\boldsymbol S_1$. Its azimuthal projection gives
a numerator quadratic in $\sin\psi_\chi^{\rm SO2}$. Factoring out
$J/(2r^3)$ as in Eq.~(\ref{eq:Omega-pre-rational}) gives the
dimensionless numerator coefficients
\begin{equation}
\begin{aligned}
H_j^{\rm SO2}
&=-\frac{(4+3m_2/m_1)L\,Q_{j+3}^{\rm SO2}}
{J[1-(\bar c_{S_1}^{\rm SO2})^2]}\,,\quad j=0,1,2\,,\\
H_3^{\rm SO2}&=0\,.
\end{aligned}
\label{eq:SO-azimuth-numerator}
\end{equation}
The denominator follows from $\sin^2\theta_{S_1}$ in the
azimuthal projection. With $H_4^{\rm SO2}$ and $H_5^{\rm SO2}$
from Eq.~(\ref{eq:precession-H45}), the SO2 rate is
\begin{equation}
\Omega_{\rm pre}^{\rm SO2}
\simeq\frac{J}{2r^3}
\frac{\sum_{k=0}^{2}H_k^{\rm SO2}\sin^k\psi_\chi^{\rm SO2}}
{(1+H_4^{\rm SO2}\sin\psi_\chi^{\rm SO2})
 (1+H_5^{\rm SO2}\sin\psi_\chi^{\rm SO2})}\,.
\label{eq:SO-azimuth-rational}
\end{equation}
The quadratic numerator and denominator in
Eq.~(\ref{eq:SO-azimuth-rational}) give a constant quotient, hence
$\Phi_2^{\rm SO2}=0$ in Eq.~(\ref{eq:Omega-pre-decomp}). The two
remaining fractions give $\Phi_3^{\rm SO2}$ and $\Phi_4^{\rm SO2}$.
Here $H_i$ denotes $H_i^{\rm SO2}$.
\begin{subequations}
\label{eq:SO-azimuth-coefficients}
\begin{align}
\Phi_1^{\rm SO2}&=\frac{J}{2r^3}\frac{H_2}{H_4H_5}\,,\qquad
\Phi_2^{\rm SO2}=0\,,\\
\Phi_3^{\rm SO2}
&=\frac{J}{2r^3}\frac{H_0H_4^2-H_1H_4+H_2}
{(H_4-H_5)H_4\sqrt{1-H_4^2}}\,,\\
\Phi_4^{\rm SO2}
&=\frac{J}{2r^3}\frac{H_0H_5^2-H_1H_5+H_2}
{(H_5-H_4)H_5\sqrt{1-H_5^2}}\,.
\end{align}
\end{subequations}
Inserting Eq.~(\ref{eq:SO-azimuth-coefficients}) into
Eq.~(\ref{eq:phi-S1}) gives the SO2 azimuth as a linear term and two inverse
tangents plus the integration constant. The inverse tangents use the SO2 phase from
Eq.~(\ref{eq:psi-reduced}) and their prefactors use its signed
frequency from Eq.~(\ref{eq:psi-frequency}). The initial condition
$\phi_{S_1}^{\rm SO2}(0)=0$ fixes $\Phi_0^{\rm SO2}$.

\section{\label{app:SO1-common-frame}
SO1 model in the common inertial frame}

The SO1 direction used in Sec.~\ref{subsec:chi-delta-relation} and the
waveform rotation in Eq.~(\ref{eq:full-rotation}) of
Sec.~\ref{sec:waveform} must both be expressed in the inertial frame
of Eq.~(\ref{eq:inertial-frame}). In SO1, $\boldsymbol S_1$ precesses about
$\boldsymbol J_1=\boldsymbol L(0)+\boldsymbol S_1(0)$, whereas the
common inertial axis is aligned with
$\boldsymbol J=\boldsymbol J_1+\boldsymbol S_2(0)$.
In SO1, the direction of $\boldsymbol S_1$ evolves as
\begin{widetext}
\begin{equation}
\begin{aligned}
\hat{\boldsymbol S}_1^{\rm SO1}(t)
={}&[\hat{\boldsymbol J}_1\cdot\hat{\boldsymbol S}_1(0)]
\hat{\boldsymbol J}_1
+\left\{\hat{\boldsymbol S}_1(0)
-[\hat{\boldsymbol J}_1\cdot\hat{\boldsymbol S}_1(0)]
\hat{\boldsymbol J}_1\right\}
\cos\!\left[\left(4+\frac{3m_2}{m_1}\right)\frac{J_1t}{2r^3}\right]\\
&+[\hat{\boldsymbol J}_1\times\hat{\boldsymbol S}_1(0)]
\sin\!\left[\left(4+\frac{3m_2}{m_1}\right)\frac{J_1t}{2r^3}\right]\,.
\end{aligned}
\label{eq:SO1-common-frame-solution}
\end{equation}
\end{widetext}
The orbital angular momentum follows from
$\boldsymbol L(t)=\boldsymbol J_1-\boldsymbol S_1(t)$.
To construct the complete rotation matrix in the common frame,
let $\boldsymbol e_i$ and $\boldsymbol e_a^{(1)}$ denote the
fixed orthonormal bases of the common and SO1 model frames,
respectively.
The constant rotation between them is
$Q_{ia}=\boldsymbol e_i\cdot\boldsymbol e_a^{(1)}$.

In the SO1 model frame, the opening angle
$\theta_{S_1,J_1}^{\rm SO1}$ is constant and the azimuth is
$\phi_{S_1,J_1}^{\rm SO1}(t)=\Omega_{\rm pre}^{\rm SO1}t$.
In the common frame, the direction of $\boldsymbol S_1$ is
\begin{equation}
\begin{pmatrix}s_x\\s_y\\s_z\end{pmatrix}
=Q\begin{pmatrix}
-\sin\theta_{S_1,J_1}^{\rm SO1}\sin\phi_{S_1,J_1}^{\rm SO1}\\
\sin\theta_{S_1,J_1}^{\rm SO1}\cos\phi_{S_1,J_1}^{\rm SO1}\\
\cos\theta_{S_1,J_1}^{\rm SO1}
\end{pmatrix}\,.
\label{eq:SO1-spin-frame-transform}
\end{equation}
Its polar and azimuthal angles are
\begin{equation}
\begin{aligned}
\theta_{S_1}^{\rm SO1}(t)&=\arccos s_z(t)\,,\\
\phi_{S_1}^{\rm SO1}(t)&=\arctan\!\left[\frac{-s_x(t)}{s_y(t)}\right]\,.
\end{aligned}
\label{eq:SO1-common-frame-angles}
\end{equation}

Using the definition of $\mathcal T$ in
Eq.~(\ref{eq:T-rotation}), we denote the spin frames constructed
from the SO1 model frame and common frame angles by $\mathcal T_1$
and $\mathcal T^{\rm SO1}$, respectively.
Since $Q\mathcal T_1$ and $\mathcal T^{\rm SO1}$ have the same
third axis, their transverse axes differ by an angle $\beta(t)$:
\begin{equation}
\left[\mathcal T^{\rm SO1}(t)\right]^T
Q\mathcal T_1(t)=R_z[\beta(t)]\,.
\label{eq:SO1-transverse-frame-angle}
\end{equation}

Aligning the initial NS principal axes gives
\begin{equation}
\begin{aligned}
\mathcal R_{\rm SO1}(t)
={}&Q\mathcal T_1(t)
R_z\!\left[-\Omega_{\rm pre}^{\rm SO1}
\cos\theta_{S_1,J_1}^{\rm SO1}\,t\right]\\
&\times\left[\mathcal T_1^T(0)Q^T\mathcal T(0)\right]
R_{\rm free}^{\rm SO1}(t)\,.
\end{aligned}
\label{eq:SO1-initial-axis-alignment}
\end{equation}
The bracket in Eq.~(\ref{eq:SO1-initial-axis-alignment}) aligns
the initial principal axes, so that
$\mathcal R_{\rm SO1}(0)=\mathcal R_{\rm Full}(0)$ for the same
initial internal rotation. The common initial direction of
$\boldsymbol S_1$ gives
$\mathcal T^{\rm SO1}(0)=\mathcal T(0)$.
The definition of $\beta$ therefore yields
\begin{equation}
\mathcal T_1^T(0)Q^T\mathcal T(0)=R_z[-\beta(0)]\,.
\label{eq:SO1-initial-transverse-rotation}
\end{equation}
Substituting this relation gives
\begin{equation}
\mathcal R_{\rm SO1}(t)
=\mathcal T^{\rm SO1}(t)
R_z\!\left[\zeta^{\rm SO1}(t)\right]
R_{\rm free}^{\rm SO1}(t)\,,
\label{eq:SO1-common-frame-rotation}
\end{equation}
where
\begin{equation}
\begin{aligned}
\zeta^{\rm SO1}(t)
={}&-\Omega_{\rm pre}^{\rm SO1}
\cos\theta_{S_1,J_1}^{\rm SO1}\,t\\
&+\beta(t)-\beta(0)\,.
\end{aligned}
\label{eq:zeta-SO1}
\end{equation}
With $\Phi_{\rm r}^{\rm SO1}(t)=\Omega_{{\rm r},0}t$,
the phase combination used with the common-frame spin angles is
\begin{equation}
\begin{aligned}
\Phi_{\rm r}^{\rm SO1}(t)+\zeta^{\rm SO1}(t)
={}&\left[\Omega_{{\rm r},0}
-\Omega_{\rm pre}^{\rm SO1}
\cos\theta_{S_1,J_1}^{\rm SO1}\right]t\\
&+\beta(t)-\beta(0)\,.
\end{aligned}
\label{eq:SO1-common-frame-total-phase}
\end{equation}

\bibliography{references}

\begin{thebibliography}{47}%
\makeatletter
\providecommand \@ifxundefined [1]{%
 \@ifx{#1\undefined}
}%
\providecommand \@ifnum [1]{%
 \ifnum #1\expandafter \@firstoftwo
 \else \expandafter \@secondoftwo
 \fi
}%
\providecommand \@ifx [1]{%
 \ifx #1\expandafter \@firstoftwo
 \else \expandafter \@secondoftwo
 \fi
}%
\providecommand \natexlab [1]{#1}%
\providecommand \enquote  [1]{``#1''}%
\providecommand \bibnamefont  [1]{#1}%
\providecommand \bibfnamefont [1]{#1}%
\providecommand \citenamefont [1]{#1}%
\providecommand \href@noop [0]{\@secondoftwo}%
\providecommand \href [0]{\begingroup \@sanitize@url \@href}%
\providecommand \@href[1]{\@@startlink{#1}\@@href}%
\providecommand \@@href[1]{\endgroup#1\@@endlink}%
\providecommand \@sanitize@url [0]{\catcode `\\12\catcode `\$12\catcode
  `\&12\catcode `\#12\catcode `\^12\catcode `\_12\catcode `\%12\relax}%
\providecommand \@@startlink[1]{}%
\providecommand \@@endlink[0]{}%
\providecommand \url  [0]{\begingroup\@sanitize@url \@url }%
\providecommand \@url [1]{\endgroup\@href {#1}{\urlprefix }}%
\providecommand \urlprefix  [0]{URL }%
\providecommand \Eprint [0]{\href }%
\providecommand \doibase [0]{https://doi.org/}%
\providecommand \selectlanguage [0]{\@gobble}%
\providecommand \bibinfo  [0]{\@secondoftwo}%
\providecommand \bibfield  [0]{\@secondoftwo}%
\providecommand \translation [1]{[#1]}%
\providecommand \BibitemOpen [0]{}%
\providecommand \bibitemStop [0]{}%
\providecommand \bibitemNoStop [0]{.\EOS\space}%
\providecommand \EOS [0]{\spacefactor3000\relax}%
\providecommand \BibitemShut  [1]{\csname bibitem#1\endcsname}%
\let\auto@bib@innerbib\@empty
\bibitem [{\citenamefont {Abbott}\ \emph {et~al.}(2016)\citenamefont {Abbott}
  \emph {et~al.}}]{abbottObservationGravitationalWaves2016}%
  \BibitemOpen
  \bibfield  {author} {\bibinfo {author} {\bibfnamefont {B.~P.}\ \bibnamefont
  {Abbott}} \emph {et~al.} (\bibinfo {collaboration} {LIGO Scientific
  Collaboration and Virgo Collaboration}),\ }\bibfield  {title} {\bibinfo
  {title} {Observation of gravitational waves from a binary black hole
  merger},\ }\href {https://doi.org/10.1103/PhysRevLett.116.061102} {\bibfield
  {journal} {\bibinfo  {journal} {Phys. Rev. Lett.}\ }\textbf {\bibinfo
  {volume} {116}},\ \bibinfo {pages} {061102} (\bibinfo {year} {2016})},\
  \Eprint {https://arxiv.org/abs/1602.03837} {arXiv:1602.03837 [gr-qc]}
  \BibitemShut {NoStop}%
\bibitem [{\citenamefont {Abbott}\ \emph {et~al.}(2017)\citenamefont {Abbott}
  \emph {et~al.}}]{abbottGW170817Observation2017}%
  \BibitemOpen
  \bibfield  {author} {\bibinfo {author} {\bibfnamefont {B.~P.}\ \bibnamefont
  {Abbott}} \emph {et~al.} (\bibinfo {collaboration} {LIGO Scientific
  Collaboration and Virgo Collaboration}),\ }\bibfield  {title} {\bibinfo
  {title} {{GW170817}: Observation of gravitational waves from a binary neutron
  star inspiral},\ }\href {https://doi.org/10.1103/PhysRevLett.119.161101}
  {\bibfield  {journal} {\bibinfo  {journal} {Phys. Rev. Lett.}\ }\textbf
  {\bibinfo {volume} {119}},\ \bibinfo {pages} {161101} (\bibinfo {year}
  {2017})},\ \Eprint {https://arxiv.org/abs/1710.05832} {arXiv:1710.05832
  [gr-qc]} \BibitemShut {NoStop}%
\bibitem [{\citenamefont {Bailes}\ \emph {et~al.}(2021)\citenamefont {Bailes}
  \emph {et~al.}}]{bailesGravitationalWavePhysics2021}%
  \BibitemOpen
  \bibfield  {author} {\bibinfo {author} {\bibfnamefont {M.}~\bibnamefont
  {Bailes}} \emph {et~al.},\ }\bibfield  {title} {\bibinfo {title}
  {Gravitational-wave physics and astronomy in the 2020s and 2030s},\ }\href
  {https://doi.org/10.1038/s42254-021-00303-8} {\bibfield  {journal} {\bibinfo
  {journal} {Nat. Rev. Phys.}\ }\textbf {\bibinfo {volume} {3}},\ \bibinfo
  {pages} {344} (\bibinfo {year} {2021})}\BibitemShut {NoStop}%
\bibitem [{\citenamefont {Flanagan}\ and\ \citenamefont
  {Hinderer}(2008)}]{flanaganConstrainingTidalLove2008}%
  \BibitemOpen
  \bibfield  {author} {\bibinfo {author} {\bibfnamefont {{\'E}.~{\'E}.}\
  \bibnamefont {Flanagan}}\ and\ \bibinfo {author} {\bibfnamefont
  {T.}~\bibnamefont {Hinderer}},\ }\bibfield  {title} {\bibinfo {title}
  {Constraining neutron-star tidal {Love} numbers with gravitational-wave
  detectors},\ }\href {https://doi.org/10.1103/PhysRevD.77.021502} {\bibfield
  {journal} {\bibinfo  {journal} {Phys. Rev. D}\ }\textbf {\bibinfo {volume}
  {77}},\ \bibinfo {pages} {021502} (\bibinfo {year} {2008})},\ \Eprint
  {https://arxiv.org/abs/0709.1915} {arXiv:0709.1915 [astro-ph]} \BibitemShut
  {NoStop}%
\bibitem [{\citenamefont {Colpi}\ \emph {et~al.}(2023)\citenamefont {Colpi},
  \citenamefont {Danzmann}, \citenamefont {Hewitson} \emph
  {et~al.}}]{colpiLISADefinitionStudy2024}%
  \BibitemOpen
  \bibfield  {author} {\bibinfo {author} {\bibfnamefont {M.}~\bibnamefont
  {Colpi}}, \bibinfo {author} {\bibfnamefont {K.}~\bibnamefont {Danzmann}},
  \bibinfo {author} {\bibfnamefont {M.}~\bibnamefont {Hewitson}}, \emph
  {et~al.},\ }\href
  {https://www.cosmos.esa.int/documents/15452792/15452811/LISA_DEFINITION_STUDY_REPORT_ESA-SCI-DIR-RP-002_Public%2B%281%29.pdf}
  {\emph {\bibinfo {title} {{LISA} Definition Study Report}}},\ \bibinfo {type}
  {Technical Report}\ \bibinfo {number} {ESA-SCI-DIR-RP-002}\ (\bibinfo
  {institution} {European Space Agency},\ \bibinfo {year} {2023})\BibitemShut
  {NoStop}%
\bibitem [{\citenamefont {{Luo}}\ \emph {et~al.}(2016)\citenamefont {{Luo}},
  \citenamefont {{Chen}}, \citenamefont {{Duan}}, \citenamefont {{Gong}},
  \citenamefont {{Hu}}, \citenamefont {{Ji}}, \citenamefont {{Liu}},
  \citenamefont {{Mei}}, \citenamefont {{Milyukov}}, \citenamefont {{Sazhin}}
  \emph {et~al.}}]{2016CQGra..33c5010L}%
  \BibitemOpen
  \bibfield  {author} {\bibinfo {author} {\bibfnamefont {J.}~\bibnamefont
  {{Luo}}}, \bibinfo {author} {\bibfnamefont {L.-S.}\ \bibnamefont {{Chen}}},
  \bibinfo {author} {\bibfnamefont {H.-Z.}\ \bibnamefont {{Duan}}}, \bibinfo
  {author} {\bibfnamefont {Y.-G.}\ \bibnamefont {{Gong}}}, \bibinfo {author}
  {\bibfnamefont {S.}~\bibnamefont {{Hu}}}, \bibinfo {author} {\bibfnamefont
  {J.}~\bibnamefont {{Ji}}}, \bibinfo {author} {\bibfnamefont {Q.}~\bibnamefont
  {{Liu}}}, \bibinfo {author} {\bibfnamefont {J.}~\bibnamefont {{Mei}}},
  \bibinfo {author} {\bibfnamefont {V.}~\bibnamefont {{Milyukov}}}, \bibinfo
  {author} {\bibfnamefont {M.}~\bibnamefont {{Sazhin}}}, \emph {et~al.},\
  }\bibfield  {title} {\bibinfo {title} {{TianQin: a space-borne gravitational
  wave detector}},\ }\href {https://doi.org/10.1088/0264-9381/33/3/035010}
  {\bibfield  {journal} {\bibinfo  {journal} {Class. Quantum Grav.}\ }\textbf
  {\bibinfo {volume} {33}},\ \bibinfo {eid} {035010} (\bibinfo {year}
  {2016})},\ \Eprint {https://arxiv.org/abs/1512.02076} {arXiv:1512.02076
  [astro-ph.IM]} \BibitemShut {NoStop}%
\bibitem [{\citenamefont {Hu}\ and\ \citenamefont
  {Wu}(2017)}]{huTaijiProgramSpace2017}%
  \BibitemOpen
  \bibfield  {author} {\bibinfo {author} {\bibfnamefont {W.-R.}\ \bibnamefont
  {Hu}}\ and\ \bibinfo {author} {\bibfnamefont {Y.-L.}\ \bibnamefont {Wu}},\
  }\bibfield  {title} {\bibinfo {title} {The {Taiji Program in Space} for
  gravitational wave physics and the nature of gravity},\ }\href
  {https://doi.org/10.1093/nsr/nwx116} {\bibfield  {journal} {\bibinfo
  {journal} {Natl. Sci. Rev.}\ }\textbf {\bibinfo {volume} {4}},\ \bibinfo
  {pages} {685} (\bibinfo {year} {2017})}\BibitemShut {NoStop}%
\bibitem [{\citenamefont {Aasi}\ \emph {et~al.}(2015)\citenamefont {Aasi} \emph
  {et~al.}}]{aasiAdvancedLIGO2015}%
  \BibitemOpen
  \bibfield  {author} {\bibinfo {author} {\bibfnamefont {J.}~\bibnamefont
  {Aasi}} \emph {et~al.} (\bibinfo {collaboration} {LIGO Scientific
  Collaboration}),\ }\bibfield  {title} {\bibinfo {title} {Advanced {LIGO}},\
  }\href {https://doi.org/10.1088/0264-9381/32/7/074001} {\bibfield  {journal}
  {\bibinfo  {journal} {Class. Quantum Grav.}\ }\textbf {\bibinfo {volume}
  {32}},\ \bibinfo {pages} {074001} (\bibinfo {year} {2015})},\ \Eprint
  {https://arxiv.org/abs/1411.4547} {arXiv:1411.4547 [gr-qc]} \BibitemShut
  {NoStop}%
\bibitem [{\citenamefont {Acernese}\ \emph {et~al.}(2015)\citenamefont
  {Acernese} \emph {et~al.}}]{acerneseAdvancedVirgo2015}%
  \BibitemOpen
  \bibfield  {author} {\bibinfo {author} {\bibfnamefont {F.}~\bibnamefont
  {Acernese}} \emph {et~al.} (\bibinfo {collaboration} {Virgo Collaboration}),\
  }\bibfield  {title} {\bibinfo {title} {Advanced {Virgo}: a second-generation
  interferometric gravitational wave detector},\ }\href
  {https://doi.org/10.1088/0264-9381/32/2/024001} {\bibfield  {journal}
  {\bibinfo  {journal} {Class. Quantum Grav.}\ }\textbf {\bibinfo {volume}
  {32}},\ \bibinfo {pages} {024001} (\bibinfo {year} {2015})},\ \Eprint
  {https://arxiv.org/abs/1408.3978} {arXiv:1408.3978 [gr-qc]} \BibitemShut
  {NoStop}%
\bibitem [{\citenamefont {Akutsu}\ \emph {et~al.}(2021)\citenamefont {Akutsu}
  \emph {et~al.}}]{akutsuKAGRADesign2021}%
  \BibitemOpen
  \bibfield  {author} {\bibinfo {author} {\bibfnamefont {T.}~\bibnamefont
  {Akutsu}} \emph {et~al.} (\bibinfo {collaboration} {KAGRA Collaboration}),\
  }\bibfield  {title} {\bibinfo {title} {Overview of {KAGRA}: Detector design
  and construction history},\ }\href {https://doi.org/10.1093/ptep/ptaa125}
  {\bibfield  {journal} {\bibinfo  {journal} {Prog. Theor. Exp. Phys.}\
  }\textbf {\bibinfo {volume} {2021}},\ \bibinfo {pages} {05A101} (\bibinfo
  {year} {2021})},\ \Eprint {https://arxiv.org/abs/2005.05574}
  {arXiv:2005.05574 [physics.ins-det]} \BibitemShut {NoStop}%
\bibitem [{\citenamefont {Abac}\ \emph
  {et~al.}(2026{\natexlab{a}})\citenamefont {Abac} \emph
  {et~al.}}]{abacScienceEinsteinTelescope2025}%
  \BibitemOpen
  \bibfield  {author} {\bibinfo {author} {\bibfnamefont {A.}~\bibnamefont
  {Abac}} \emph {et~al.},\ }\bibfield  {title} {\bibinfo {title} {The
  {{Science}} of the {{Einstein Telescope}}},\ }\href
  {https://doi.org/10.1088/1475-7516/2026/03/081} {\bibfield  {journal}
  {\bibinfo  {journal} {J. Cosmol. Astropart. Phys.}\ }\textbf {\bibinfo
  {volume} {2026}}\bibfield  {number} {\bibinfo  {number} { (03)},\ \bibinfo
  {pages} {081}},\ }\Eprint {https://arxiv.org/abs/2503.12263}
  {arXiv:2503.12263 [gr-qc]} \BibitemShut {NoStop}%
\bibitem [{\citenamefont {Evans}\ \emph {et~al.}(2021)\citenamefont {Evans}
  \emph {et~al.}}]{evansCosmicExplorerHorizon2021}%
  \BibitemOpen
  \bibfield  {author} {\bibinfo {author} {\bibfnamefont {M.}~\bibnamefont
  {Evans}} \emph {et~al.},\ }\href
  {https://dcc.cosmicexplorer.org/CE-P2100003/public} {\emph {\bibinfo {title}
  {A Horizon Study for {Cosmic Explorer}: Science, Observatories, and
  Community}}},\ \bibinfo {type} {Technical Report}\ \bibinfo {number}
  {CE-P2100003-v7}\ (\bibinfo  {institution} {Cosmic Explorer},\ \bibinfo
  {year} {2021})\BibitemShut {NoStop}%
\bibitem [{\citenamefont {Abac}\ \emph
  {et~al.}(2025{\natexlab{a}})\citenamefont {Abac} \emph
  {et~al.}}]{lvkKnownPulsarsO4a2025}%
  \BibitemOpen
  \bibfield  {author} {\bibinfo {author} {\bibfnamefont {A.~G.}\ \bibnamefont
  {Abac}} \emph {et~al.} (\bibinfo {collaboration} {LIGO Scientific
  Collaboration, Virgo Collaboration, and KAGRA Collaboration}),\ }\bibfield
  {title} {\bibinfo {title} {Search for continuous gravitational waves from
  known pulsars in the first part of the fourth {LIGO--Virgo--KAGRA} observing
  run},\ }\href {https://doi.org/10.3847/1538-4357/adb3a0} {\bibfield
  {journal} {\bibinfo  {journal} {Astrophys. J.}\ }\textbf {\bibinfo {volume}
  {983}},\ \bibinfo {pages} {99} (\bibinfo {year} {2025}{\natexlab{a}})},\
  \Eprint {https://arxiv.org/abs/2501.01495} {arXiv:2501.01495 [astro-ph.HE]}
  \BibitemShut {NoStop}%
\bibitem [{\citenamefont {Abac}\ \emph
  {et~al.}(2026{\natexlab{b}})\citenamefont {Abac} \emph
  {et~al.}}]{lvkNarrowbandSearches2026}%
  \BibitemOpen
  \bibfield  {author} {\bibinfo {author} {\bibfnamefont {A.~G.}\ \bibnamefont
  {Abac}} \emph {et~al.} (\bibinfo {collaboration} {LIGO Scientific
  Collaboration, Virgo Collaboration, and KAGRA Collaboration}),\ }\bibfield
  {title} {\bibinfo {title} {Narrowband searches for continuous gravitational
  waves from known pulsars in the first two parts of the fourth
  {LIGO--Virgo--KAGRA} observing run},\ }\href
  {https://doi.org/10.3847/1538-4357/ae77fc} {\bibfield  {journal} {\bibinfo
  {journal} {Astrophys. J.}\ }\textbf {\bibinfo {volume} {1005}},\ \bibinfo
  {pages} {221} (\bibinfo {year} {2026}{\natexlab{b}})},\ \Eprint
  {https://arxiv.org/abs/2603.25938} {arXiv:2603.25938 [gr-qc]} \BibitemShut
  {NoStop}%
\bibitem [{\citenamefont {Abac}\ \emph
  {et~al.}(2026{\natexlab{c}})\citenamefont {Abac} \emph
  {et~al.}}]{lvkSupernovaRemnants2026}%
  \BibitemOpen
  \bibfield  {author} {\bibinfo {author} {\bibfnamefont {A.~G.}\ \bibnamefont
  {Abac}} \emph {et~al.} (\bibinfo {collaboration} {LIGO Scientific
  Collaboration, Virgo Collaboration, and KAGRA Collaboration}),\ }\bibfield
  {title} {\bibinfo {title} {Searches for continuous gravitational waves from
  supernova remnants in the first part of the {LIGO-Virgo-KAGRA} fourth
  observing run},\ }\href {https://doi.org/10.3847/1538-4357/ae6263} {\bibfield
   {journal} {\bibinfo  {journal} {Astrophys. J.}\ }\textbf {\bibinfo {volume}
  {1004}},\ \bibinfo {pages} {204} (\bibinfo {year} {2026}{\natexlab{c}})},\
  \Eprint {https://arxiv.org/abs/2603.25808} {arXiv:2603.25808 [gr-qc]}
  \BibitemShut {NoStop}%
\bibitem [{\citenamefont {{LIGO Scientific Collaboration}}\ \emph
  {et~al.}(2026)\citenamefont {{LIGO Scientific Collaboration}}, \citenamefont
  {{Virgo Collaboration}},\ and\ \citenamefont {{KAGRA
  Collaboration}}}]{collaborationAllskySearchesContinuous2026}%
  \BibitemOpen
  \bibfield  {author} {\bibinfo {author} {\bibnamefont {{LIGO Scientific
  Collaboration}}}, \bibinfo {author} {\bibnamefont {{Virgo Collaboration}}},\
  and\ \bibinfo {author} {\bibnamefont {{KAGRA Collaboration}}},\ }\href
  {https://doi.org/10.48550/arXiv.2603.14168} {\bibinfo {title} {All-sky
  {{Searches}} for {{Continuous Gravitational Waves}} from {{Isolated Neutron
  Stars}} in the {{Data}} from the {{First Part}} of the {{Fourth
  LIGO-Virgo-KAGRA Observing Run}}}} (\bibinfo {year} {2026}),\ \Eprint
  {https://arxiv.org/abs/2603.14168} {arXiv:2603.14168 [gr-qc]} \BibitemShut
  {NoStop}%
\bibitem [{\citenamefont {Abac}\ \emph
  {et~al.}(2025{\natexlab{b}})\citenamefont {Abac} \emph
  {et~al.}}]{collaborationAllskySearchContinuous2025a}%
  \BibitemOpen
  \bibfield  {author} {\bibinfo {author} {\bibfnamefont {A.~G.}\ \bibnamefont
  {Abac}} \emph {et~al.} (\bibinfo {collaboration} {LIGO Scientific
  Collaboration, Virgo Collaboration, and KAGRA Collaboration}),\ }\href
  {https://doi.org/10.48550/arXiv.2511.16863} {\bibinfo {title} {All-sky search
  for continuous gravitational-wave signals from unknown neutron stars in
  binary systems in the first part of the fourth {{LIGO-Virgo-KAGRA}} observing
  run}} (\bibinfo {year} {2025}{\natexlab{b}}),\ \Eprint
  {https://arxiv.org/abs/2511.16863} {arXiv:2511.16863 [gr-qc]} \BibitemShut
  {NoStop}%
\bibitem [{\citenamefont {Covas}\ \emph {et~al.}(2026)\citenamefont {Covas},
  \citenamefont {Papa},\ and\ \citenamefont
  {Prix}}]{covasWideParameterSpace2026}%
  \BibitemOpen
  \bibfield  {author} {\bibinfo {author} {\bibfnamefont {P.~B.}\ \bibnamefont
  {Covas}}, \bibinfo {author} {\bibfnamefont {M.~A.}\ \bibnamefont {Papa}},\
  and\ \bibinfo {author} {\bibfnamefont {R.}~\bibnamefont {Prix}},\ }\bibfield
  {title} {\bibinfo {title} {Wide parameter-space {O3} search for continuous
  gravitational waves from unknown neutron stars in binary systems},\ }\href
  {https://doi.org/10.3847/1538-4357/ae993e} {\bibfield  {journal} {\bibinfo
  {journal} {Astrophys. J.}\ }\textbf {\bibinfo {volume} {1009}},\ \bibinfo
  {pages} {54} (\bibinfo {year} {2026})},\ \Eprint
  {https://arxiv.org/abs/2605.14728} {arXiv:2605.14728 [gr-qc]} \BibitemShut
  {NoStop}%
\bibitem [{\citenamefont {Feng}\ \emph {et~al.}(2024)\citenamefont {Feng},
  \citenamefont {Chen}, \citenamefont {Liu}, \citenamefont {Wang},\ and\
  \citenamefont {Mohanty}}]{fengInferringBinaryParameters2024}%
  \BibitemOpen
  \bibfield  {author} {\bibinfo {author} {\bibfnamefont {W.-F.}\ \bibnamefont
  {Feng}}, \bibinfo {author} {\bibfnamefont {J.-W.}\ \bibnamefont {Chen}},
  \bibinfo {author} {\bibfnamefont {T.}~\bibnamefont {Liu}}, \bibinfo {author}
  {\bibfnamefont {Y.}~\bibnamefont {Wang}},\ and\ \bibinfo {author}
  {\bibfnamefont {S.~D.}\ \bibnamefont {Mohanty}},\ }\bibfield  {title}
  {\bibinfo {title} {Inferring binary parameters with dual-line gravitational
  wave detection from tight inspiraling double neutron stars},\ }\href
  {https://doi.org/10.1103/PhysRevD.109.043033} {\bibfield  {journal} {\bibinfo
   {journal} {Phys. Rev. D}\ }\textbf {\bibinfo {volume} {109}},\ \bibinfo
  {pages} {043033} (\bibinfo {year} {2024})}\BibitemShut {NoStop}%
\bibitem [{\citenamefont {Feng}\ and\ \citenamefont
  {Shao}(2025)}]{fengGalacticDoubleNeutron2025}%
  \BibitemOpen
  \bibfield  {author} {\bibinfo {author} {\bibfnamefont {W.-F.}\ \bibnamefont
  {Feng}}\ and\ \bibinfo {author} {\bibfnamefont {L.}~\bibnamefont {Shao}},\
  }\bibfield  {title} {\bibinfo {title} {Galactic double neutron stars as
  dual-line gravitational-wave sources: {{Prospects}} with {{LISA}} and
  {{Cosmic Explorer}}},\ }\href {https://doi.org/10.1103/bqtw-vdws} {\bibfield
  {journal} {\bibinfo  {journal} {Phys. Rev. D}\ }\textbf {\bibinfo {volume}
  {112}},\ \bibinfo {pages} {043023} (\bibinfo {year} {2025})},\ \Eprint
  {https://arxiv.org/abs/2505.05900} {arXiv:2505.05900 [gr-qc]} \BibitemShut
  {NoStop}%
\bibitem [{\citenamefont {Hu}\ and\ \citenamefont
  {Freire}(2024)}]{huMeasuringLenseThirring2024}%
  \BibitemOpen
  \bibfield  {author} {\bibinfo {author} {\bibfnamefont {H.}~\bibnamefont
  {Hu}}\ and\ \bibinfo {author} {\bibfnamefont {P.~C.~C.}\ \bibnamefont
  {Freire}},\ }\bibfield  {title} {\bibinfo {title} {Measuring the
  {Lense--Thirring} orbital precession and the neutron star moment of inertia
  with pulsars},\ }\href {https://doi.org/10.3390/universe10040160} {\bibfield
  {journal} {\bibinfo  {journal} {Universe}\ }\textbf {\bibinfo {volume}
  {10}},\ \bibinfo {pages} {160} (\bibinfo {year} {2024})},\ \Eprint
  {https://arxiv.org/abs/2403.18785} {arXiv:2403.18785 [gr-qc]} \BibitemShut
  {NoStop}%
\bibitem [{\citenamefont {Riles}(2023)}]{rilesSearchesContinuousWave2023}%
  \BibitemOpen
  \bibfield  {author} {\bibinfo {author} {\bibfnamefont {K.}~\bibnamefont
  {Riles}},\ }\bibfield  {title} {\bibinfo {title} {Searches for
  continuous-wave gravitational radiation},\ }\href
  {https://doi.org/10.1007/s41114-023-00044-3} {\bibfield  {journal} {\bibinfo
  {journal} {Living Rev. Relativ.}\ }\textbf {\bibinfo {volume} {26}},\
  \bibinfo {pages} {3} (\bibinfo {year} {2023})},\ \Eprint
  {https://arxiv.org/abs/2206.06447} {arXiv:2206.06447 [astro-ph.HE]}
  \BibitemShut {NoStop}%
\bibitem [{\citenamefont {Gittins}(2024)}]{gittinsNeutronStarMountains2024}%
  \BibitemOpen
  \bibfield  {author} {\bibinfo {author} {\bibfnamefont {F.}~\bibnamefont
  {Gittins}},\ }\bibfield  {title} {\bibinfo {title} {Gravitational waves from
  neutron-star mountains},\ }\href {https://doi.org/10.1088/1361-6382/ad1c35}
  {\bibfield  {journal} {\bibinfo  {journal} {Class. Quantum Grav.}\ }\textbf
  {\bibinfo {volume} {41}},\ \bibinfo {pages} {043001} (\bibinfo {year}
  {2024})},\ \Eprint {https://arxiv.org/abs/2401.01670} {arXiv:2401.01670
  [gr-qc]} \BibitemShut {NoStop}%
\bibitem [{\citenamefont {Andersson}(1998)}]{anderssonUnstableModes1998}%
  \BibitemOpen
  \bibfield  {author} {\bibinfo {author} {\bibfnamefont {N.}~\bibnamefont
  {Andersson}},\ }\bibfield  {title} {\bibinfo {title} {A new class of unstable
  modes of rotating relativistic stars},\ }\href
  {https://doi.org/10.1086/305919} {\bibfield  {journal} {\bibinfo  {journal}
  {Astrophys. J.}\ }\textbf {\bibinfo {volume} {502}},\ \bibinfo {pages} {708}
  (\bibinfo {year} {1998})},\ \Eprint {https://arxiv.org/abs/gr-qc/9706075}
  {arXiv:gr-qc/9706075} \BibitemShut {NoStop}%
\bibitem [{\citenamefont {Zimmermann}\ and\ \citenamefont
  {Szedenits}(1979)}]{zimmermannGravitationalWavesRotating1979}%
  \BibitemOpen
  \bibfield  {author} {\bibinfo {author} {\bibfnamefont {M.}~\bibnamefont
  {Zimmermann}}\ and\ \bibinfo {author} {\bibfnamefont {E.}~\bibnamefont
  {Szedenits}, \bibfnamefont {Jr.}},\ }\bibfield  {title} {\bibinfo {title}
  {Gravitational waves from rotating and precessing rigid bodies: {{Simple}}
  models and applications to pulsars},\ }\href
  {https://doi.org/10.1103/PhysRevD.20.351} {\bibfield  {journal} {\bibinfo
  {journal} {Phys. Rev. D}\ }\textbf {\bibinfo {volume} {20}},\ \bibinfo
  {pages} {351} (\bibinfo {year} {1979})}\BibitemShut {NoStop}%
\bibitem [{\citenamefont
  {Zimmermann}(1980)}]{zimmermannGravitationalWavesRotating1980}%
  \BibitemOpen
  \bibfield  {author} {\bibinfo {author} {\bibfnamefont {M.}~\bibnamefont
  {Zimmermann}},\ }\bibfield  {title} {\bibinfo {title} {Gravitational waves
  from rotating and precessing rigid bodies. {{II}}. {{General}} solutions and
  computationally useful formulas},\ }\href
  {https://doi.org/10.1103/PhysRevD.21.891} {\bibfield  {journal} {\bibinfo
  {journal} {Phys. Rev. D}\ }\textbf {\bibinfo {volume} {21}},\ \bibinfo
  {pages} {891} (\bibinfo {year} {1980})}\BibitemShut {NoStop}%
\bibitem [{\citenamefont {Van
  Den~Broeck}(2005)}]{vandenbroeckGravitationalWaveSpectrum2005}%
  \BibitemOpen
  \bibfield  {author} {\bibinfo {author} {\bibfnamefont {C.}~\bibnamefont {Van
  Den~Broeck}},\ }\bibfield  {title} {\bibinfo {title} {The gravitational wave
  spectrum of non-axisymmetric, freely precessing neutron stars},\ }\href
  {https://doi.org/10.1088/0264-9381/22/9/022} {\bibfield  {journal} {\bibinfo
  {journal} {Class. Quantum Grav.}\ }\textbf {\bibinfo {volume} {22}},\
  \bibinfo {pages} {1825} (\bibinfo {year} {2005})}\BibitemShut {NoStop}%
\bibitem [{\citenamefont {Gao}\ \emph {et~al.}(2020)\citenamefont {Gao},
  \citenamefont {Shao}, \citenamefont {Xu}, \citenamefont {Sun}, \citenamefont
  {Liu},\ and\ \citenamefont {Xu}}]{gaoTriaxiallyDeformedFreely2020}%
  \BibitemOpen
  \bibfield  {author} {\bibinfo {author} {\bibfnamefont {Y.}~\bibnamefont
  {Gao}}, \bibinfo {author} {\bibfnamefont {L.}~\bibnamefont {Shao}}, \bibinfo
  {author} {\bibfnamefont {R.}~\bibnamefont {Xu}}, \bibinfo {author}
  {\bibfnamefont {L.}~\bibnamefont {Sun}}, \bibinfo {author} {\bibfnamefont
  {C.}~\bibnamefont {Liu}},\ and\ \bibinfo {author} {\bibfnamefont {R.-X.}\
  \bibnamefont {Xu}},\ }\bibfield  {title} {\bibinfo {title} {Triaxially
  deformed freely precessing neutron stars: Continuous electromagnetic and
  gravitational radiation},\ }\href {https://doi.org/10.1093/mnras/staa2476}
  {\bibfield  {journal} {\bibinfo  {journal} {Mon. Not. R. Astron. Soc.}\
  }\textbf {\bibinfo {volume} {498}},\ \bibinfo {pages} {1826} (\bibinfo {year}
  {2020})}\BibitemShut {NoStop}%
\bibitem [{\citenamefont {Jaranowski}\ \emph {et~al.}(1998)\citenamefont
  {Jaranowski}, \citenamefont {Kr{\'o}lak},\ and\ \citenamefont
  {Schutz}}]{jaranowskiDataAnalysisGravitationalwave1998}%
  \BibitemOpen
  \bibfield  {author} {\bibinfo {author} {\bibfnamefont {P.}~\bibnamefont
  {Jaranowski}}, \bibinfo {author} {\bibfnamefont {A.}~\bibnamefont
  {Kr{\'o}lak}},\ and\ \bibinfo {author} {\bibfnamefont {B.~F.}\ \bibnamefont
  {Schutz}},\ }\bibfield  {title} {\bibinfo {title} {Data analysis of
  gravitational-wave signals from spinning neutron stars: {{The}} signal and
  its detection},\ }\href {https://doi.org/10.1103/PhysRevD.58.063001}
  {\bibfield  {journal} {\bibinfo  {journal} {Phys. Rev. D}\ }\textbf {\bibinfo
  {volume} {58}},\ \bibinfo {pages} {063001} (\bibinfo {year}
  {1998})}\BibitemShut {NoStop}%
\bibitem [{\citenamefont {Wette}(2023)}]{wetteSearchesContinuous2023}%
  \BibitemOpen
  \bibfield  {author} {\bibinfo {author} {\bibfnamefont {K.}~\bibnamefont
  {Wette}},\ }\bibfield  {title} {\bibinfo {title} {Searches for continuous
  gravitational waves from neutron stars: A twenty-year retrospective},\ }\href
  {https://doi.org/10.1016/j.astropartphys.2023.102880} {\bibfield  {journal}
  {\bibinfo  {journal} {Astropart. Phys.}\ }\textbf {\bibinfo {volume} {153}},\
  \bibinfo {pages} {102880} (\bibinfo {year} {2023})},\ \bibinfo {note}
  {corrigendum: doi:10.1016/j.astropartphys.2026.103229},\ \Eprint
  {https://arxiv.org/abs/2305.07106} {arXiv:2305.07106 [gr-qc]} \BibitemShut
  {NoStop}%
\bibitem [{\citenamefont {Poutanen}\ \emph {et~al.}(2024)\citenamefont
  {Poutanen} \emph {et~al.}}]{poutanenStudyingGeometry2024}%
  \BibitemOpen
  \bibfield  {author} {\bibinfo {author} {\bibfnamefont {J.}~\bibnamefont
  {Poutanen}} \emph {et~al.},\ }\bibfield  {title} {\bibinfo {title} {Studying
  geometry of the ultraluminous x-ray pulsar {Swift J0243.6+6124} using x-ray
  and optical polarimetry},\ }\href
  {https://doi.org/10.1051/0004-6361/202450696} {\bibfield  {journal} {\bibinfo
   {journal} {Astron. Astrophys.}\ }\textbf {\bibinfo {volume} {691}},\
  \bibinfo {pages} {A123} (\bibinfo {year} {2024})}\BibitemShut {NoStop}%
\bibitem [{\citenamefont {Feng}\ \emph {et~al.}(2023)\citenamefont {Feng},
  \citenamefont {Liu}, \citenamefont {Chen}, \citenamefont {Wang},\ and\
  \citenamefont {Mohanty}}]{fengEffectsSpinorbitCoupling2023}%
  \BibitemOpen
  \bibfield  {author} {\bibinfo {author} {\bibfnamefont {W.-F.}\ \bibnamefont
  {Feng}}, \bibinfo {author} {\bibfnamefont {T.}~\bibnamefont {Liu}}, \bibinfo
  {author} {\bibfnamefont {J.-W.}\ \bibnamefont {Chen}}, \bibinfo {author}
  {\bibfnamefont {Y.}~\bibnamefont {Wang}},\ and\ \bibinfo {author}
  {\bibfnamefont {S.~D.}\ \bibnamefont {Mohanty}},\ }\bibfield  {title}
  {\bibinfo {title} {Effects of spin-orbit coupling on gravitational waveforms
  from a triaxial nonaligned neutron star in a binary system},\ }\href
  {https://doi.org/10.1103/PhysRevD.108.063035} {\bibfield  {journal} {\bibinfo
   {journal} {Phys. Rev. D}\ }\textbf {\bibinfo {volume} {108}},\ \bibinfo
  {pages} {063035} (\bibinfo {year} {2023})}\BibitemShut {NoStop}%
\bibitem [{\citenamefont {Feng}\ \emph {et~al.}(2025)\citenamefont {Feng},
  \citenamefont {Liu}, \citenamefont {Wang},\ and\ \citenamefont
  {Shao}}]{fengEffectsOrbitalEccentricity2025}%
  \BibitemOpen
  \bibfield  {author} {\bibinfo {author} {\bibfnamefont {W.-F.}\ \bibnamefont
  {Feng}}, \bibinfo {author} {\bibfnamefont {T.}~\bibnamefont {Liu}}, \bibinfo
  {author} {\bibfnamefont {Y.}~\bibnamefont {Wang}},\ and\ \bibinfo {author}
  {\bibfnamefont {L.}~\bibnamefont {Shao}},\ }\bibfield  {title} {\bibinfo
  {title} {Effects of orbital eccentricity on continuous gravitational
  waveforms from triaxially deformed precessing neutron stars in tight
  binaries},\ }\href {https://doi.org/10.1103/PhysRevD.111.023053} {\bibfield
  {journal} {\bibinfo  {journal} {Phys. Rev. D}\ }\textbf {\bibinfo {volume}
  {111}},\ \bibinfo {pages} {023053} (\bibinfo {year} {2025})}\BibitemShut
  {NoStop}%
\bibitem [{\citenamefont {Apostolatos}\ \emph {et~al.}(1994)\citenamefont
  {Apostolatos}, \citenamefont {Cutler}, \citenamefont {Sussman},\ and\
  \citenamefont {Thorne}}]{apostolatosSpininducedOrbitalPrecession1994}%
  \BibitemOpen
  \bibfield  {author} {\bibinfo {author} {\bibfnamefont {T.~A.}\ \bibnamefont
  {Apostolatos}}, \bibinfo {author} {\bibfnamefont {C.}~\bibnamefont {Cutler}},
  \bibinfo {author} {\bibfnamefont {G.~J.}\ \bibnamefont {Sussman}},\ and\
  \bibinfo {author} {\bibfnamefont {K.~S.}\ \bibnamefont {Thorne}},\ }\bibfield
   {title} {\bibinfo {title} {Spin-induced orbital precession and its
  modulation of the gravitational waveforms from merging binaries},\ }\href
  {https://doi.org/10.1103/PhysRevD.49.6274} {\bibfield  {journal} {\bibinfo
  {journal} {Phys. Rev. D}\ }\textbf {\bibinfo {volume} {49}},\ \bibinfo
  {pages} {6274} (\bibinfo {year} {1994})}\BibitemShut {NoStop}%
\bibitem [{\citenamefont {Kesden}\ \emph {et~al.}(2015)\citenamefont {Kesden},
  \citenamefont {Gerosa}, \citenamefont {O'Shaughnessy}, \citenamefont
  {Berti},\ and\ \citenamefont
  {Sperhake}}]{kesdenEffectivePotentialsMorphological2015}%
  \BibitemOpen
  \bibfield  {author} {\bibinfo {author} {\bibfnamefont {M.}~\bibnamefont
  {Kesden}}, \bibinfo {author} {\bibfnamefont {D.}~\bibnamefont {Gerosa}},
  \bibinfo {author} {\bibfnamefont {R.}~\bibnamefont {O'Shaughnessy}}, \bibinfo
  {author} {\bibfnamefont {E.}~\bibnamefont {Berti}},\ and\ \bibinfo {author}
  {\bibfnamefont {U.}~\bibnamefont {Sperhake}},\ }\bibfield  {title} {\bibinfo
  {title} {Effective {{Potentials}} and {{Morphological Transitions}} for
  {{Binary Black Hole Spin Precession}}},\ }\href
  {https://doi.org/10.1103/PhysRevLett.114.081103} {\bibfield  {journal}
  {\bibinfo  {journal} {Phys. Rev. Lett.}\ }\textbf {\bibinfo {volume} {114}},\
  \bibinfo {pages} {081103} (\bibinfo {year} {2015})}\BibitemShut {NoStop}%
\bibitem [{\citenamefont {Chatziioannou}\ \emph {et~al.}(2017)\citenamefont
  {Chatziioannou}, \citenamefont {Klein}, \citenamefont {Yunes},\ and\
  \citenamefont {Cornish}}]{chatziioannouConstructingGravitationalWaves2017}%
  \BibitemOpen
  \bibfield  {author} {\bibinfo {author} {\bibfnamefont {K.}~\bibnamefont
  {Chatziioannou}}, \bibinfo {author} {\bibfnamefont {A.}~\bibnamefont
  {Klein}}, \bibinfo {author} {\bibfnamefont {N.}~\bibnamefont {Yunes}},\ and\
  \bibinfo {author} {\bibfnamefont {N.}~\bibnamefont {Cornish}},\ }\bibfield
  {title} {\bibinfo {title} {Constructing gravitational waves from generic
  spin-precessing compact binary inspirals},\ }\href
  {https://doi.org/10.1103/PhysRevD.95.104004} {\bibfield  {journal} {\bibinfo
  {journal} {Phys. Rev. D}\ }\textbf {\bibinfo {volume} {95}},\ \bibinfo
  {pages} {104004} (\bibinfo {year} {2017})}\BibitemShut {NoStop}%
\bibitem [{\citenamefont {LaHaye}\ \emph {et~al.}(2023)\citenamefont {LaHaye},
  \citenamefont {Yang}, \citenamefont {Bonga},\ and\ \citenamefont
  {Lyu}}]{lahayeEfficientFullyPrecessing2023}%
  \BibitemOpen
  \bibfield  {author} {\bibinfo {author} {\bibfnamefont {M.}~\bibnamefont
  {LaHaye}}, \bibinfo {author} {\bibfnamefont {H.}~\bibnamefont {Yang}},
  \bibinfo {author} {\bibfnamefont {B.}~\bibnamefont {Bonga}},\ and\ \bibinfo
  {author} {\bibfnamefont {Z.}~\bibnamefont {Lyu}},\ }\bibfield  {title}
  {\bibinfo {title} {Efficient fully precessing gravitational waveforms for
  binaries with neutron stars},\ }\href
  {https://doi.org/10.1103/PhysRevD.108.043018} {\bibfield  {journal} {\bibinfo
   {journal} {Phys. Rev. D}\ }\textbf {\bibinfo {volume} {108}},\ \bibinfo
  {pages} {043018} (\bibinfo {year} {2023})},\ \Eprint
  {https://arxiv.org/abs/2212.04657} {arXiv:2212.04657 [gr-qc]} \BibitemShut
  {NoStop}%
\bibitem [{\citenamefont {Klein}(2021)}]{kleinEFPEEfficientFully2021}%
  \BibitemOpen
  \bibfield  {author} {\bibinfo {author} {\bibfnamefont {A.}~\bibnamefont
  {Klein}},\ }\href {https://doi.org/10.48550/arXiv.2106.10291} {\bibinfo
  {title} {{{EFPE}}: {{Efficient}} fully precessing eccentric gravitational
  waveforms for binaries with long inspirals}} (\bibinfo {year} {2021}),\
  \Eprint {https://arxiv.org/abs/2106.10291} {arXiv:2106.10291 [gr-qc]}
  \BibitemShut {NoStop}%
\bibitem [{\citenamefont {Colin}\ \emph {et~al.}(2026)\citenamefont {Colin},
  \citenamefont {Tanay},\ and\ \citenamefont
  {Bernard}}]{colinAnalyticalSolutionSpinning2026}%
  \BibitemOpen
  \bibfield  {author} {\bibinfo {author} {\bibfnamefont {T.}~\bibnamefont
  {Colin}}, \bibinfo {author} {\bibfnamefont {S.}~\bibnamefont {Tanay}},\ and\
  \bibinfo {author} {\bibfnamefont {L.}~\bibnamefont {Bernard}},\ }\bibfield
  {title} {\bibinfo {title} {Analytical solution of spinning, eccentric binary
  black hole dynamics at the second post-newtonian order},\ }\href
  {https://doi.org/10.1103/tr9z-qky6} {\bibfield  {journal} {\bibinfo
  {journal} {Phys. Rev. D}\ }\textbf {\bibinfo {volume} {114}},\ \bibinfo
  {pages} {064051} (\bibinfo {year} {2026})},\ \Eprint
  {https://arxiv.org/abs/2603.20031} {arXiv:2603.20031 [gr-qc]} \BibitemShut
  {NoStop}%
\bibitem [{\citenamefont {Boyle}\ \emph {et~al.}(2011)\citenamefont {Boyle},
  \citenamefont {Owen},\ and\ \citenamefont
  {Pfeiffer}}]{boyleGeometricApproachPrecession2011}%
  \BibitemOpen
  \bibfield  {author} {\bibinfo {author} {\bibfnamefont {M.}~\bibnamefont
  {Boyle}}, \bibinfo {author} {\bibfnamefont {R.}~\bibnamefont {Owen}},\ and\
  \bibinfo {author} {\bibfnamefont {H.~P.}\ \bibnamefont {Pfeiffer}},\
  }\bibfield  {title} {\bibinfo {title} {Geometric approach to the precession
  of compact binaries},\ }\href {https://doi.org/10.1103/PhysRevD.84.124011}
  {\bibfield  {journal} {\bibinfo  {journal} {Phys. Rev. D}\ }\textbf {\bibinfo
  {volume} {84}},\ \bibinfo {pages} {124011} (\bibinfo {year} {2011})},\
  \Eprint {https://arxiv.org/abs/1110.2965} {arXiv:1110.2965 [gr-qc]}
  \BibitemShut {NoStop}%
\bibitem [{\citenamefont {Cutler}\ and\ \citenamefont
  {Jones}(2001)}]{cutlerGravitationalWaveDamping2001}%
  \BibitemOpen
  \bibfield  {author} {\bibinfo {author} {\bibfnamefont {C.}~\bibnamefont
  {Cutler}}\ and\ \bibinfo {author} {\bibfnamefont {D.~I.}\ \bibnamefont
  {Jones}},\ }\bibfield  {title} {\bibinfo {title} {Gravitational wave damping
  of neutron star wobble},\ }\href {https://doi.org/10.1103/PhysRevD.63.024002}
  {\bibfield  {journal} {\bibinfo  {journal} {Phys. Rev. D}\ }\textbf {\bibinfo
  {volume} {63}},\ \bibinfo {pages} {024002} (\bibinfo {year} {2001})},\
  \Eprint {https://arxiv.org/abs/gr-qc/0008021} {arXiv:gr-qc/0008021 [gr-qc]}
  \BibitemShut {NoStop}%
\bibitem [{\citenamefont {Pnigouras}\ \emph {et~al.}(2024)\citenamefont
  {Pnigouras}, \citenamefont {Gittins}, \citenamefont {Nanda}, \citenamefont
  {Andersson},\ and\ \citenamefont
  {Jones}}]{pnigourasDynamicalTidesSpinning2023}%
  \BibitemOpen
  \bibfield  {author} {\bibinfo {author} {\bibfnamefont {P.}~\bibnamefont
  {Pnigouras}}, \bibinfo {author} {\bibfnamefont {F.}~\bibnamefont {Gittins}},
  \bibinfo {author} {\bibfnamefont {A.}~\bibnamefont {Nanda}}, \bibinfo
  {author} {\bibfnamefont {N.}~\bibnamefont {Andersson}},\ and\ \bibinfo
  {author} {\bibfnamefont {D.~I.}\ \bibnamefont {Jones}},\ }\bibfield  {title}
  {\bibinfo {title} {The dynamical tides of spinning {{Newtonian}} stars},\
  }\href {https://doi.org/10.1093/mnras/stad3593} {\bibfield  {journal}
  {\bibinfo  {journal} {Mon. Not. R. Astron. Soc.}\ }\textbf {\bibinfo {volume}
  {527}},\ \bibinfo {pages} {8409} (\bibinfo {year} {2024})}\BibitemShut
  {NoStop}%
\bibitem [{\citenamefont {Krishnendu}\ \emph {et~al.}(2017)\citenamefont
  {Krishnendu}, \citenamefont {Arun},\ and\ \citenamefont
  {Mishra}}]{krishnenduTestingBinaryBlack2017}%
  \BibitemOpen
  \bibfield  {author} {\bibinfo {author} {\bibfnamefont {N.~V.}\ \bibnamefont
  {Krishnendu}}, \bibinfo {author} {\bibfnamefont {K.~G.}\ \bibnamefont
  {Arun}},\ and\ \bibinfo {author} {\bibfnamefont {C.~K.}\ \bibnamefont
  {Mishra}},\ }\bibfield  {title} {\bibinfo {title} {Testing the binary black
  hole nature of a compact binary coalescence},\ }\href
  {https://doi.org/10.1103/PhysRevLett.119.091101} {\bibfield  {journal}
  {\bibinfo  {journal} {Phys. Rev. Lett.}\ }\textbf {\bibinfo {volume} {119}},\
  \bibinfo {pages} {091101} (\bibinfo {year} {2017})},\ \Eprint
  {https://arxiv.org/abs/1701.06318} {arXiv:1701.06318 [gr-qc]} \BibitemShut
  {NoStop}%
\bibitem [{\citenamefont {Lyu}\ \emph {et~al.}(2024)\citenamefont {Lyu},
  \citenamefont {LaHaye}, \citenamefont {Yang},\ and\ \citenamefont
  {Bonga}}]{lyuProbingSpininducedQuadrupole2024}%
  \BibitemOpen
  \bibfield  {author} {\bibinfo {author} {\bibfnamefont {Z.}~\bibnamefont
  {Lyu}}, \bibinfo {author} {\bibfnamefont {M.}~\bibnamefont {LaHaye}},
  \bibinfo {author} {\bibfnamefont {H.}~\bibnamefont {Yang}},\ and\ \bibinfo
  {author} {\bibfnamefont {B.}~\bibnamefont {Bonga}},\ }\bibfield  {title}
  {\bibinfo {title} {Probing spin-induced quadrupole moments in precessing
  compact binaries},\ }\href {https://doi.org/10.1103/PhysRevD.109.064081}
  {\bibfield  {journal} {\bibinfo  {journal} {Phys. Rev. D}\ }\textbf {\bibinfo
  {volume} {109}},\ \bibinfo {pages} {064081} (\bibinfo {year}
  {2024})}\BibitemShut {NoStop}%
\bibitem [{\citenamefont {Buonanno}\ \emph {et~al.}(2003)\citenamefont
  {Buonanno}, \citenamefont {Chen},\ and\ \citenamefont
  {Vallisneri}}]{buonannoDetectingGravitationalWaves2003}%
  \BibitemOpen
  \bibfield  {author} {\bibinfo {author} {\bibfnamefont {A.}~\bibnamefont
  {Buonanno}}, \bibinfo {author} {\bibfnamefont {Y.}~\bibnamefont {Chen}},\
  and\ \bibinfo {author} {\bibfnamefont {M.}~\bibnamefont {Vallisneri}},\
  }\bibfield  {title} {\bibinfo {title} {Detecting gravitational waves from
  precessing binaries of spinning compact objects: Adiabatic limit},\ }\href
  {https://doi.org/10.1103/PhysRevD.67.104025} {\bibfield  {journal} {\bibinfo
  {journal} {Phys. Rev. D}\ }\textbf {\bibinfo {volume} {67}},\ \bibinfo
  {pages} {104025} (\bibinfo {year} {2003})},\ \bibinfo {note} {erratum: Phys.
  Rev. D 74, 029904 (2006)},\ \Eprint {https://arxiv.org/abs/gr-qc/0211087}
  {arXiv:gr-qc/0211087} \BibitemShut {NoStop}%
\bibitem [{\citenamefont {Cho}\ and\ \citenamefont
  {Lee}(2019)}]{choAnalyticKeplerianType2019}%
  \BibitemOpen
  \bibfield  {author} {\bibinfo {author} {\bibfnamefont {G.}~\bibnamefont
  {Cho}}\ and\ \bibinfo {author} {\bibfnamefont {H.~M.}\ \bibnamefont {Lee}},\
  }\bibfield  {title} {\bibinfo {title} {Analytic keplerian-type
  parametrization for general spinning compact binaries with leading order
  spin-orbit interactions},\ }\href
  {https://doi.org/10.1103/PhysRevD.100.044046} {\bibfield  {journal} {\bibinfo
   {journal} {Phys. Rev. D}\ }\textbf {\bibinfo {volume} {100}},\ \bibinfo
  {pages} {044046} (\bibinfo {year} {2019})},\ \Eprint
  {https://arxiv.org/abs/1908.02927} {arXiv:1908.02927 [gr-qc]} \BibitemShut
  {NoStop}%
\bibitem [{\citenamefont
  {Brizard}(2009)}]{brizard2007primerellipticfunctionsapplications}%
  \BibitemOpen
  \bibfield  {author} {\bibinfo {author} {\bibfnamefont {A.~J.}\ \bibnamefont
  {Brizard}},\ }\bibfield  {title} {\bibinfo {title} {A primer on elliptic
  functions with applications in classical mechanics},\ }\href
  {https://doi.org/10.1088/0143-0807/30/4/007} {\bibfield  {journal} {\bibinfo
  {journal} {Eur. J. Phys.}\ }\textbf {\bibinfo {volume} {30}},\ \bibinfo
  {pages} {729} (\bibinfo {year} {2009})},\ \Eprint
  {https://arxiv.org/abs/0711.4064} {arXiv:0711.4064 [physics.class-ph]}
  \BibitemShut {NoStop}%
\end{thebibliography}%

\end{document}